\documentclass[
 reprint,
 amsmath,amssymb,
 aps,
 prl,
]{revtex4-2}

\allowdisplaybreaks 

\usepackage{graphicx}
\usepackage{bm}
\usepackage{braket}
\usepackage[colorlinks=true,bookmarks=false,citecolor=blue,urlcolor=black,linkcolor=blue]{hyperref}

\usepackage{enumitem}

\usepackage{mathtools}

\usepackage{amsthm}
\newtheorem{theorem}{Theorem}
\newtheorem*{lemma*}{Lemma}
\newtheorem*{proposition*}{Proposition}

\usepackage{etoolbox}

\makeatletter
\patchcmd{\frontmatter@abstract@produce}
  {\vskip200\p@\@plus1fil
   \penalty-200\relax
   \vskip-200\p@\@plus-1fil}
  {}
  {}
  {}
\makeatother

\makeatletter
\let\savedhangfromsection\@hangfrom@section
\let\savedsectioncntformat\@sectioncntformat
\makeatother

\newcommand{\lamd}[1]{\bm{\lambda}^{\downarrow}(#1)}
\newcommand{\fnpmatrix}[1]{\mbox{\footnotesize\setlength{\arraycolsep}{2pt}\medmuskip=2mu $\begin{pmatrix}#1\end{pmatrix}$}}

\begin{document}

\title{Coherence Spectrum Transformation in Nonunitary Wave Scattering}

\author{Shiyu Li}
\affiliation{Department of Electrical and Computer Engineering and Microelectronics Research Center, The University of Texas at Austin, Austin, Texas 78712, USA}

\author{Cheng Guo}
\email{chengguo@utexas.edu}
\affiliation{Department of Electrical and Computer Engineering and Microelectronics Research Center, The University of Texas at Austin, Austin, Texas 78712, USA}

\begin{abstract}
We establish an exact theory of coherence spectrum transformation in nonunitary wave scattering. For any linear system and input coherence, we prove the attainable output spectra are fully determined by a determinant equality and Horn's inequalities—necessary and sufficient conditions from matrix theory applied to coherence physics for the first time. Every allowed spectrum is physically realizable via unitary control of the input; we solve this inverse problem constructively via manifold optimization. The results apply to any linear system regardless of geometry or scattering strength.
\end{abstract}
\maketitle

\textit{Introduction}---Coherence—the statistical correlation structure of waves—underpins interference, diffraction, imaging, and metrology across optical, acoustic, and quantum systems~\cite{wolf2007,mandel2013}. For multidimensional waves, coherence is completely characterized by the eigenvalue spectrum of the coherency matrix, known as the coherence spectrum~\cite{born1999book,goodman2000book,guo2025major,saleh2025}. Controlling this spectrum is vital to wave-based technologies: interferometric metrology~\cite{Hariharan1991,udem2002,abbott2016} and holography~\cite{schnars1994,genevet2015,javidi2021} require high coherence, while optical coherence tomography~\cite{huang1991,fercher2003,de2017} and artifact-mitigated imaging~\cite{considine1966,grimes1967} exploit low coherence. When waves pass through systems with loss or gain, nonunitary scattering reshapes the coherence spectrum, offering a direct route to coherence control. A central question follows: given an arbitrary scattering system and input coherence, what output coherence spectra are attainable, and how can every attainable spectrum be physically realized?
 
Prior work on coherence transformation by scattering has been restricted to highly symmetrical geometries (e.g., spheres~\cite{schouten2019,marasinghe2010,schouten2024} or cylinders~\cite{lindberg2006,hyde2013}) or weakly scattering media treated perturbatively~\cite{pieroni1970,yura1989,visser2006,gbur2007,wang2010,wang2010a,ding2011}. Moreover, these studies quantify coherence through two-point correlation functions~\cite{schouten2019,marasinghe2010,schouten2024,lindberg2006,hyde2013,pieroni1970,yura1989,visser2006,gbur2007,wang2010,wang2010a,pestourie2022} or scalar descriptors such as the coherence length~\cite{ding2011,pierrat2005} and intensity correlation $g^{(2)}$~\cite{kondakci2015,kondakci2016,kondakci2017}—measures that do not capture the full coherence spectrum of multidimensional waves. An exact theory of coherence spectrum transformation for arbitrary linear scattering has thus remained an open problem.
 
In this Letter, we provide a complete answer. We establish that for any linear system and input coherence, the attainable eigenvalue spectra of the output coherency matrix are exactly characterized by a determinant equality together with Horn's inequalities~\cite{horn1962eigenvalues,klyachko1998stable,knutson1999,fulton2000,bhatia2001}. Every spectrum within these bounds is physically realizable via unitary control of the input; we solve this inverse problem constructively through manifold optimization. From these results, we derive the attainable power-normalized coherence spectra. Because the theory depends only on the scattering matrix and input coherence spectrum, it applies to any linear wave system, regardless of geometry or scattering strength.

\begin{figure}[t]
\centering
\includegraphics[width=0.48\textwidth]{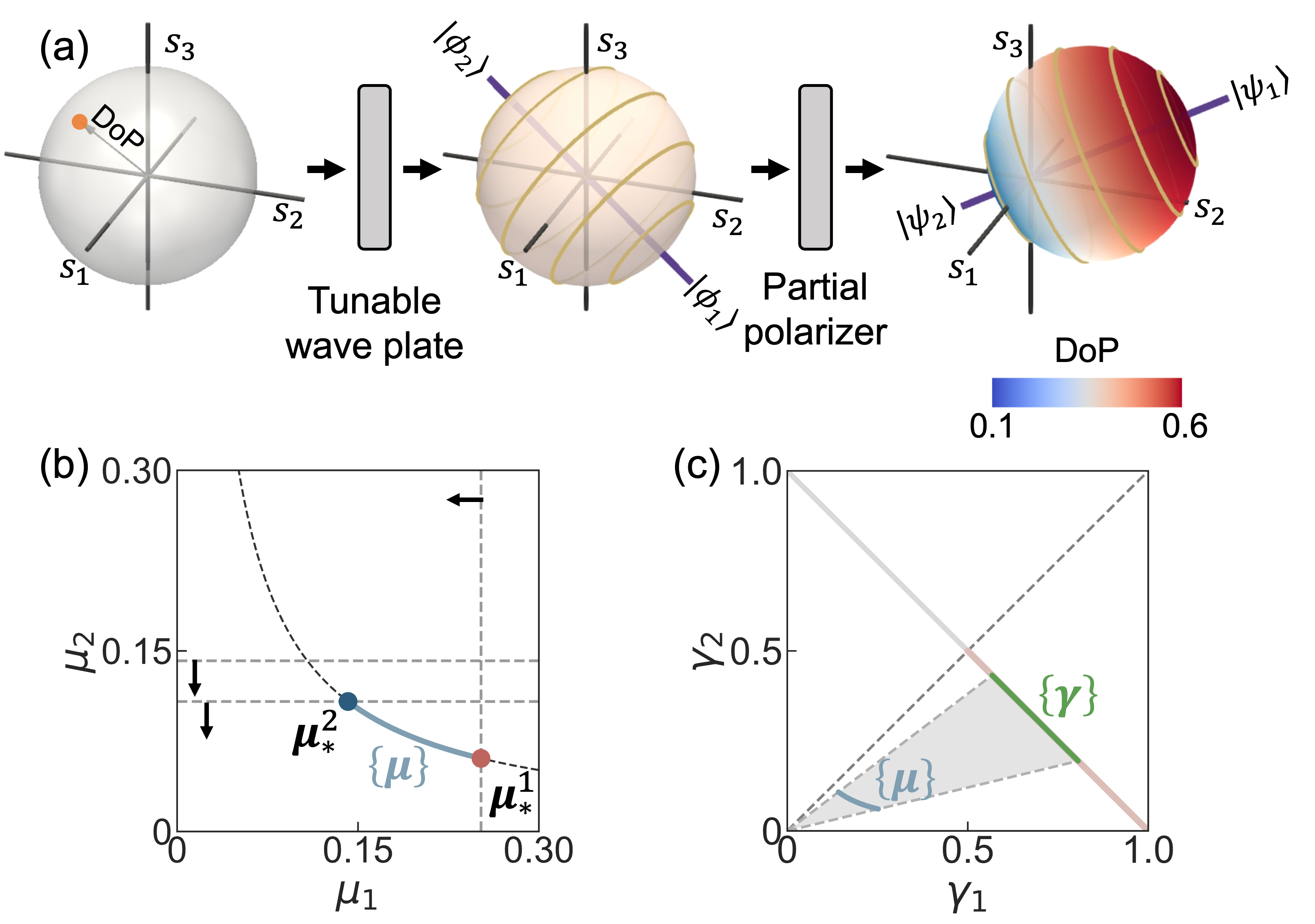}
\caption{Degree-of-polarization transformation through a partial polarizer, for $\bm{g}=(0.70,0.30)$ and $\bm{\sigma}=(0.60,0.45)$. (a) Poincar\'e sphere: the input state (orange dot, left), the sphere of inputs the tunable wave plate can produce (middle), and their outputs after the fixed partial polarizer (right; ellipsoid colored by output DoP). Purple axes mark the principal polarizations $|\phi_1\rangle$ and $|\phi_2\rangle$ (middle) and the output polarizations $|\psi_1\rangle$ and $|\psi_2\rangle$ (right). Gold rings are contours of equal output DoP. (b) The attainable output eigenvalues $(\mu_1,\mu_2)$ form the blue arc between $\bm{\mu}_{\star}^1$ (red) and $\bm{\mu}_{\star}^2$ (dark blue). The dashed curve is the hyperbola $\mu_1\mu_2=\mathrm{const}$; the dashed lines are the bounds of Eq.~\eqref{eq:upper_inequality-n=2}, arrows toward the allowed side. (c) The attainable output coherence spectra $\bm{\gamma}$ (green) are the radial projection (shaded cone) of the arc onto $\Delta_2^\downarrow$ (pink).}
\label{fig:Fig1}
\end{figure}

\textit{Illustrative examples}---We first illustrate, with two examples, what the coherence spectrum means, why nonunitary scattering reshapes it, and how unitary control of the input steers it. The simplest multidimensional wave is a partially polarized beam with $n=2$ modes~\cite{wolf2007}. Such a beam is an incoherent mixture of two orthogonally polarized beams $|p_1\rangle$ and $|p_2\rangle$ with powers $g_1 \geq g_2$, described by the coherency matrix
\begin{equation}\label{eq:polarizer_G}
    G = g_1 |p_1\rangle\langle p_1| + g_2 |p_2\rangle\langle p_2|.
\end{equation}
The coherence spectrum $\bm{g}=(g_1,g_2)$ is a real vector that describes how the power is split between the two mutually incoherent components. We normalize the input power such that $\operatorname{Tr} G = g_1 + g_2 = 1$. The degree of polarization DoP is $g_1-g_2$, which is $1$ for a fully polarized beam and $0$ for an unpolarized one.

A partial polarizer converts a pair of orthogonal polarizations $|\phi_1\rangle$ and $|\phi_2\rangle$ into another orthogonal pair $|\psi_1\rangle$ and $|\psi_2\rangle$ with real transmission amplitudes $\sigma_1 \geq \sigma_2$~\cite{cerjan2017}:
\begin{equation}\label{eq:polarizer_S}
    S = \sigma_1 \ket{\psi_1}\bra{\phi_1} + \sigma_2 \ket{\psi_2}\bra{\phi_2}.
\end{equation}
We call $|\phi_1\rangle$ and $|\phi_2\rangle$ the principal polarizations of the polarizer. The output beam is described by the unnormalized coherency matrix
\begin{equation}\label{eq:polarizer_Gamma}
    \Gamma = S G S^\dagger = \mu_1 |q_1\rangle\langle q_1| + \mu_2 |q_2\rangle\langle q_2|.
\end{equation}
It is again an incoherent mixture of two orthogonal polarizations $|q_1\rangle$ and $|q_2\rangle$, with powers $\bm{\mu}=(\mu_1,\mu_2)$, $\mu_1 \geq \mu_2$. Its trace $\operatorname{Tr}\Gamma = \mu_1+\mu_2$ is the total transmitted power. The normalized vector $\bm{\gamma}=\bm{\mu}/\operatorname{Tr}\Gamma$ is the output coherence spectrum, and the output DoP is $\gamma_1-\gamma_2$.

The polarizer can reshape the coherence spectrum, $\bm{\gamma} \neq \bm{g}$, because its two principal polarizations are transmitted differently, $\sigma_1 \neq \sigma_2$. The output spectrum $\bm{\gamma}$ depends not only on $\bm{g}$ and $\bm{\sigma}$ but also on the alignment between $(|p_1\rangle, |p_2\rangle)$ and $(|\phi_1\rangle, |\phi_2\rangle)$. When $|p_1\rangle = |\phi_1\rangle$ and $|p_2\rangle = |\phi_2\rangle$, the major polarization $|p_1\rangle$ is attenuated least and the minor polarization $|p_2\rangle$ most, so the output DoP is maximal, with $\bm{\mu}_{\star}^{1} = (\sigma_1^2 g_1, \sigma_2^2 g_2)$. When $|p_1\rangle = |\phi_2\rangle$ and $|p_2\rangle = |\phi_1\rangle$, the major polarization is attenuated most and the minor least, so the output DoP is minimal, with $\bm{\mu}_{\star}^{2} = (\sigma_1^2 g_2, \sigma_2^2 g_1)^{\downarrow}$, where $\downarrow$ sorts components in non-increasing order. In contrast, when $\sigma_1 = \sigma_2$, all polarizations are transmitted equally, and $\bm{\gamma} = \bm{g}$ for every alignment. Thus the coherence spectrum changes only when polarizations are transmitted unequally.

This alignment dependence enables unitary control of the input to steer $\bm{\gamma}$. A tunable wave plate before the polarizer transforms the input as $G \to U G U^\dagger$ with $U$ unitary. It leaves the input spectrum $\bm{g}$ unchanged but rotates $(|p_1\rangle, |p_2\rangle)$ relative to $(|\phi_1\rangle, |\phi_2\rangle)$, and thus steers the output spectrum $\bm{\gamma}$. Figure~\ref{fig:Fig1}(a) shows this on the Poincar\'e sphere: the wave plate moves the input state over the whole sphere of radius equal to the input DoP. The polarizer maps this sphere onto an ellipsoid shifted from the origin, so the output DoP varies from its maximum for $|p_1\rangle = |\phi_1\rangle$ to its minimum for $|p_1\rangle = |\phi_2\rangle$.

The two questions of this Letter now read: which output spectra can the wave plate reach, and which setting reaches a target one? The output $\bm{\mu}$ depends on the setting only through a single number between 0 and 1, the overlap $\zeta = |\langle\phi_1|p_1\rangle|^2$. The product $\mu_1\mu_2 = \det\Gamma$ is independent of the setting, so every $\bm{\mu}$ lies on one hyperbola. The transmitted power $\mu_1+\mu_2$ rises linearly with $\zeta$. The wave plate therefore reaches exactly the arc of this hyperbola between $\bm{\mu}_{\star}^{1}$ ($\zeta=1$) and $\bm{\mu}_{\star}^{2}$ ($\zeta=0$) [Fig.~\ref{fig:Fig1}(b)]. Normalizing by the power projects this arc radially onto the segment of attainable $\bm{\gamma}$ [Fig.~\ref{fig:Fig1}(c)]. A target on the arc is fixed by its power, so it is reached by any setting whose overlap $\zeta$ gives that power. One parameter thus settles both questions for $n=2$.

\begin{figure}[t]
\centering
\includegraphics[width=0.48\textwidth]{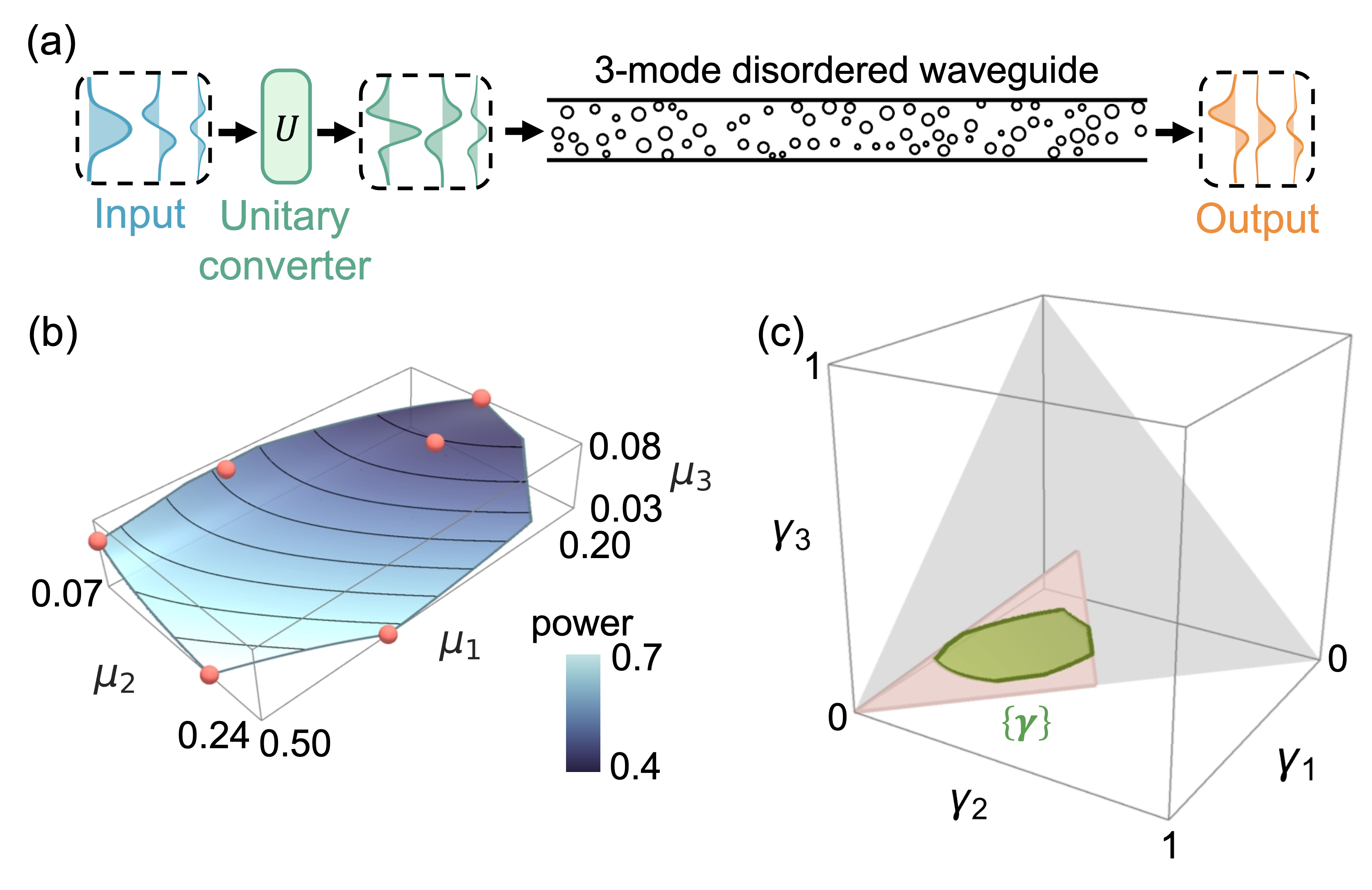}
\caption{Coherence spectrum transformation through a three-mode disordered waveguide, for $\bm{g}=(0.60,0.30,0.10)$ and $\bm{\sigma}=(0.90,0.80,0.50)$. (a) Schematic: the input modes (blue), the unitary converter $U$ and the converted modes (green), the disordered waveguide, and the output modes (orange). (b) The attainable output eigenvalues $(\mu_1,\mu_2,\mu_3)$ form the colored patch; color and black contours give the total power. Red dots mark the six aligned outputs $\bm{\mu}_{\star}^{1,\dots,6}$. (c) The attainable output coherence spectra $\bm{\gamma}$ (green) are the radial projection of the patch onto $\Delta_3^\downarrow$ (pink) within the simplex (gray).}
\label{fig:Fig2}
\end{figure}

The problem becomes harder for $n \geq 3$ modes. Consider a three-mode disordered waveguide [Fig.~\ref{fig:Fig2}(a); simulation details in SM~I~\cite{SM}]. A partially coherent input wave passes through a unitary converter and then through the waveguide. Its coherency matrix transforms as $G \to UGU^\dagger \to \Gamma[U] = t\,UGU^\dagger t^\dagger$, where $U$ is the unitary matrix of the converter and $t$ is the field transmission matrix of the waveguide. This setup directly generalizes the polarizer example, and the same two questions arise.

Figure~\ref{fig:Fig2}(b) shows the attainable $\bm{\mu}$: a two-dimensional patch on the surface $\mu_1\mu_2\mu_3 = \det(tGt^\dagger)$, with curved edges. The six red points $\bm{\mu}_{\star}^{1,\dots,6}$ are the outputs when the three eigenmodes of $UGU^\dagger$ are aligned in one of the $3! = 6$ possible orders with the three eigenmodes of $t^\dagger t$, the input eigenchannels of the waveguide. Only four of them are corners; the other two lie strictly inside the patch. Figure~\ref{fig:Fig2}(c) shows the attainable $\bm{\gamma}$, the radial projection of the patch onto the plane $\gamma_1+\gamma_2+\gamma_3=1$. For $n \geq 3$, the aligned settings thus no longer delimit the attainable sets, which calls for a general theory.

\textit{Setup}---Consider an $n$-port linear system characterized by a scattering matrix
\begin{equation}
    S = \sum_{i=1}^{n} \sigma_i \ket{\psi_i}\bra{\phi_i},
\end{equation}
where $\bm{\sigma} = (\sigma_1,\ldots,\sigma_n)$ are the singular values of $S$ sorted in non-increasing order. The right and left singular vectors $\ket{\phi_i}$ and $\ket{\psi_i}$ are the input and output scattering eigenchannels, respectively. The scattering rank, $\operatorname{rank}S = \lVert \bm{\sigma} \rVert_0$, counts the non-null scattering channels, where $\lVert \cdot \rVert_0$ denotes the $L_0$-norm.

A coherent input wave, represented by an $n$-dimensional vector $\bm{a}$, scatters into the output wave
\begin{equation}\label{eq:output_b}
    \bm{b} = S \bm{a}.
\end{equation}
A partially coherent input is a statistical mixture of coherent waves described by the coherency matrix~\cite{yamazoe2012,okoro2017}
\begin{equation}\label{eq:input_G}
    G = \braket{\bm{a}\bm{a}^{\dagger}},
\end{equation}
where $\braket{\cdot}$ denotes the ensemble average.  We normalize the input power such that $\operatorname{Tr} G = 1$.  The output wave is characterized by the unnormalized coherency matrix
\begin{equation}\label{eq:Gamma}
    \Gamma = \braket{\bm{b}\bm{b}^{\dagger}} = S G S^{\dagger}.
\end{equation}

We examine how scattering transforms wave coherence. The input coherence is characterized by the eigenvalues of $G$, referred to as the \textit{input coherence spectrum}:
\begin{equation}\label{eq:lambda_G}
    \bm{g} \coloneqq \bm{\lambda}^{\downarrow}(G) = (g_1, \ldots, g_n),
\end{equation}
where $\bm{\lambda}^{\downarrow}(\cdot)$ denotes the vector of eigenvalues sorted in non-increasing order. The corresponding eigenvectors of $G$ are the input coherence eigenmodes. The input rank, $\operatorname{rank} G = \lVert\bm{g}\rVert_0$, counts the non-null input coherence eigenmodes and is a coarse measure of coherence~\cite{harling2024,harling2024a,harling2025}.

Similarly, the output power and coherence are characterized by the eigenvalues of $\Gamma$:
\begin{equation}\label{eq:lambda_Gamma}
    \bm{\mu} \coloneqq \bm{\lambda}^{\downarrow}(\Gamma) = (\mu_1, \ldots, \mu_n).
\end{equation}
The output power is $\operatorname{Tr}\Gamma = \lVert \bm{\mu} \rVert_{1} = \sum_{i=1}^{n} \mu_{i}$, where $\lVert \cdot \rVert_{1}$ denotes the $L_1$-norm.  The \textit{output coherence spectrum} is
\begin{equation}\label{eq:spectra}
    \bm{\gamma} \coloneqq \frac{\bm{\mu}}{\operatorname{Tr} \Gamma}
    = (\gamma_{1}, \dots, \gamma_{n}).
\end{equation}
The corresponding eigenvectors of $\Gamma$ are the output coherence eigenmodes. The output rank, $\operatorname{rank} \Gamma = \lVert\bm{\mu}\rVert_0$, counts the non-null output coherence eigenmodes.

Our primary objective is to determine the attainable values of $\bm{\mu}$ and $\bm{\gamma}$ given a fixed $S$ matrix and input coherence spectrum $\bm{g}$. As the examples show, inputs with the same $\bm{g}$ can yield different output spectra. Consider the unitary transformation
\begin{equation}\label{eq:G_U}
    G \to G[U] = U G U^{\dagger},
\end{equation}
where $U \in U(n)$ is an $n \times n$ unitary matrix.  This process, known as \textit{unitary control}~\cite{cao2022,guo2024a,guo2024b,guo2025,guo2025major}, can be implemented using  programmable unitary converters~\cite{reck1994,miller2013,miller2013self,miller2013self-config,carolan2015,clements2016,wilkes2016,annoni2017,miller2017,harris2018,pai2019,morizur2010,labroille2014,roques-carmes2024,hashemi2026}. It rotates the input coherence eigenmodes relative to the input scattering eigenchannels. The corresponding output coherency matrix transforms as
\begin{equation}\label{eq:Gamma_U}
    \Gamma \to \Gamma[U] = S U G U^{\dagger} S^{\dagger}.
\end{equation}
The transformed input $G[U]$ retains the same power and coherence spectrum as $G$. Moreover, the set $\{G[U] \mid U \in U(n)\}$ encompasses \textit{all} input states with unit power and coherence spectrum $\bm{g}$.  In contrast, the output power $\operatorname{Tr}\Gamma[U]$~\cite{guo2024a,guo2024b}, eigenvalues $\bm{\mu}[U]$, and coherence spectrum $\bm{\gamma}[U]$ are $U$-dependent.

Experimentally, implementing $U$ may alter the coupling efficiency into the system, so the injected power can depend on $U$. Denoting this efficiency by $\eta[U]$, the measured output coherency matrix is $\eta[U]\,\Gamma[U]$. Its eigenvalues are $\eta[U]\,\bm{\mu}[U]$, whereas its coherence spectrum remains $\bm{\gamma}[U]$. Calibrating $\eta[U]$ is therefore needed to determine $\bm{\mu}[U]$ but not $\bm{\gamma}[U]$.

\textit{Problem}---Given $\bm{g}$ and $S$, we pose two questions.

\noindent \textbf{Question 1:} What are the sets of all attainable output eigenvalues, coherence spectra, and ranks,
\begin{equation}\label{eq:set_mu}
    \{\bm{\mu}\} \coloneqq \{\bm{\mu}[U]\}, \; \{\bm{\gamma}\} \coloneqq \{\bm{\gamma}[U]\}, \; \{\operatorname{rank}\} \coloneqq \{\operatorname{rank} \Gamma[U]\},
\end{equation}
with $U$ ranging over $U(n)$?

\noindent \textbf{Question 2:} Given $G$, $S$, and a target $\bm{\mu}_t \in \{ \bm{\mu} \}$ or $\bm{\gamma}_t \in \{ \bm{\gamma} \}$, find $U_{\mu}, U_{\gamma} \in U(n)$ such that
\begin{equation}\label{eq:inverse_eigenvalue}
    \bm{\mu}[U_{\mu}] = \bm{\mu}_{t} \quad \text{or} \quad \bm{\gamma}[U_{\gamma}] = \bm{\gamma}_{t}.
\end{equation}

\textit{Rank}---We first determine the set of output ranks $\{\operatorname{rank}\}$ given $\bm{g}$ and $S$.  Using Sylvester's inequality~\cite{horn2012}, we obtain that $\{\operatorname{rank}\}$ comprises all integers $x$ satisfying
\begin{equation}\label{eq:rank}
\max\{0,\lVert \bm{g} \rVert_{0} + \operatorname{rank} S  - n \} \leq x  \leq \min\{\lVert \bm{g} \rVert_{0},\operatorname{rank}S\}.
\end{equation}
The upper bound states that the output rank can exceed neither the input rank, since deterministic scattering cannot create new incoherent components, nor the scattering rank, since only the non-null scattering channels transmit. The lower bound states that the output rank can fall below the input rank by at most the number of null scattering channels, $\operatorname{nullity} S = n - \operatorname{rank}S$.

\textit{Eigenvalues}---We now determine the set of output eigenvalues $\{\bm{\mu}\}$ given $\bm{g}$ and $S$.  We introduce a notation $\mathcal{D}_n = \{ (x_1, \ldots, x_n) \in \mathbb{R}^n : x_1 \geq \ldots \geq x_n \geq 0 \}$.

We first present explicit results for small $n$ when all components of $\bm{g}$ and $\bm{\sigma}$ are strictly positive. For $n=2$,
\begin{align}
        \{ \bm{\mu} \} = \{ (&\mu_1,\mu_2) \in \mathcal{D}_2 \mid
        \mu_1\mu_2 = \sigma^2_1\sigma^2_2 g_1 g_2 \nonumber, \\
        &\mu_1 \leq \sigma^2_1 g_1, \;
    \mu_2 \leq \sigma^2_1 g_2, \;
    \mu_2 \leq \sigma^2_2 g_1 \}.\label{eq:upper_inequality-n=2}
    \end{align}
For $n=3$,
\begin{align}
        \{ \bm{\mu} \} = \{(&\mu_1,\mu_2,\mu_3) \in \mathcal{D}_3 \mid 
        \mu_1 \mu_2 \mu_3 = \sigma^2_1\sigma^2_2\sigma^2_3 g_1 g_2 g_3,  \nonumber \\
&\mu_1 \leq \sigma^2_1 g_1, \  
    \mu_2 \leq \sigma^2_1 g_2, \ 
    \mu_2 \leq \sigma^2_2 g_1 \nonumber,\\
    &\mu_3 \leq \sigma^2_1 g_3, \ 
    \mu_3 \leq \sigma^2_3 g_1, \ 
    \mu_3 \leq \sigma^2_2 g_2  \nonumber,\\
    &\mu_1 \mu_2 \leq \sigma^2_1\sigma^2_2 g_1 g_2, \quad
    \mu_1 \mu_3 \leq \sigma^2_1\sigma^2_2 g_1 g_3  \nonumber ,\\
    &\mu_1 \mu_3 \leq \sigma^2_1\sigma^2_3 g_1 g_2, \quad
    \mu_2 \mu_3 \leq \sigma^2_1\sigma^2_2 g_2 g_3, \nonumber \\
    &\mu_2 \mu_3 \leq \sigma^2_2\sigma^2_3 g_1 g_2, \quad
    \mu_2 \mu_3 \leq \sigma^2_1\sigma^2_3 g_1 g_3 \}.\label{eq:upper_inequality-n=3}
    \end{align}

\begin{figure}[tb]
\centering
\includegraphics[width=0.48\textwidth]{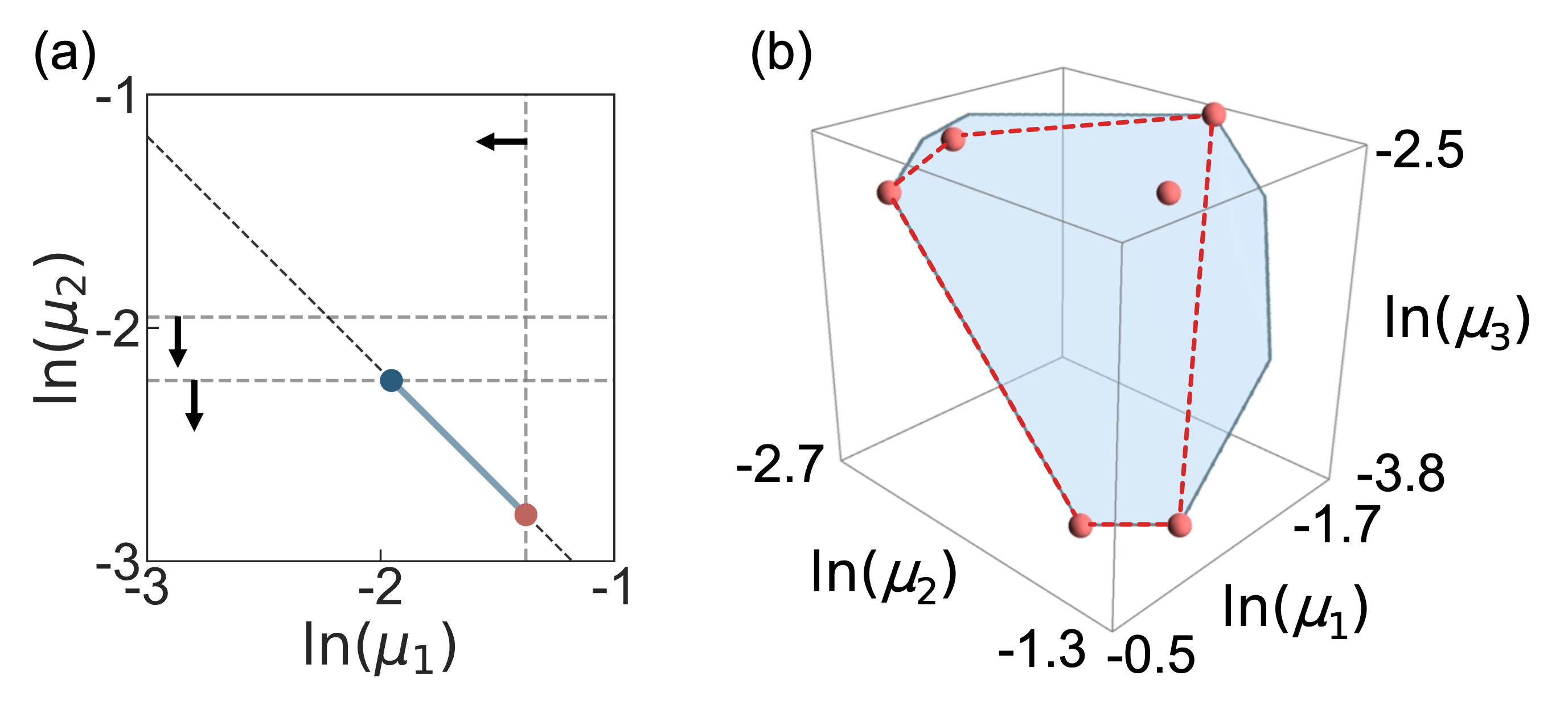}
\caption{Logarithms of the attainable output eigenvalues for the examples in Figs.~\ref{fig:Fig1}(b) and~\ref{fig:Fig2}(b). (a) $n=2$: $\{\ln\bm{\mu}\}$ is the straight blue segment between $\ln\bm{\mu}_{\star}^{1}$ (red) and $\ln\bm{\mu}_{\star}^{2}$ (dark blue); dashed lines are those of Fig.~\ref{fig:Fig1}(b) in logarithmic coordinates. (b) $n=3$: $\{\ln\bm{\mu}\}$ is the blue convex polygon, which contains the convex hull (red dashed) of $\ln\bm{\mu}_{\star}^{1,\dots,6}$ (red dots).}
\label{fig:Fig3}
\end{figure}

These results illustrate our main theorem [Theorem~2 in part~\ref{sec:proof_Horn} of End Matter]: For an $n$-port system with given $\bm{g}$ and $S$, 
\begin{align}
        \{ \bm{\mu} \} = &\{\bm{\mu} \in \mathcal{D}_n \mid
        \prod _{k=1}^n \mu_k = \prod_{i=1}^n \sigma_i^2 \prod_{j=1}^n g_j, 
        \label{eq:determinant_equality}\\
        &\prod_{k \in K} \mu_k \leq \prod_{i \in I} \sigma_i^2 \prod_{j \in J} g_j, \label{eq:upper_inequality} \\
        &\prod_{k \in \bar{K}} \mu_{k} \geq \prod_{i \in \bar{I}} \sigma_{i}^2 \prod_{j \in \bar{J}} g_{j}, \label{eq:lower_inequality} \\
        &\forall (I,J,K) \in T_r^n, \; r = 1,2,\ldots,n-1 \} \label{eq:admissible_triple}.
\end{align}
Here $\bar{I}$, $\bar{J}$, $\bar{K}$ are the complements of $I$, $J$, $K$ in $\{1,\ldots,n\}$. If all components of $\bm{g}$ and $\bm{\sigma}$ are strictly positive, \eqref{eq:upper_inequality} and \eqref{eq:lower_inequality} are equivalent under Eq.~\eqref{eq:determinant_equality}, and either one suffices. If $\bm{g}$ or $\bm{\sigma}$ contains zero components, Eq.~\eqref{eq:determinant_equality} reduces to $0=0$, and for each admissible triple one of \eqref{eq:upper_inequality} and \eqref{eq:lower_inequality} becomes trivial while the other may remain informative, so both must be kept (see part~\ref{sec:zero_eigenvalue} of End Matter).

Here~\eqref{eq:determinant_equality} is the determinant equality~\cite{horn2012}; \eqref{eq:upper_inequality} comprises the multiplicative Horn's inequalities~\cite{horn1962eigenvalues,klyachko1998stable,knutson1999,fulton2000,klyachko2000,bhatia2001}. $I$, $J$, $K$ are increasingly ordered subsets of $\{1,2,\ldots,n\}$ of the same cardinality $r<n$.  The set $T^n_r$ of admissible triples $(I,J,K)$ of cardinality $r$ is defined by induction on $r$~\cite{fulton2000,bhatia2001}: $(I,J,K)$ is in $T^{n}_r$ if
\begin{equation}
\sum\limits_{u= 1}^{r} i_u + \sum\limits_{v=1}^{r} j_v = \sum\limits_{w=1}^{r} k_w + \frac{r(r+1)}{2}, 
\end{equation}
and, for $r>1$, for all $1\leq p\leq r-1$ and all $(I',J',K')\in T^{r}_{p}$,
\begin{equation}
\sum\limits_{u\in I'} i_u + \sum\limits_{v \in J'} j_v \leq \sum\limits_{w \in K'} k_{w} + \frac{p(p+1)}{2}.
\end{equation} 
The number of inequalities~\eqref{eq:upper_inequality} grows rapidly: $3$, $12$, $41$, $142$, $522$, and $2062$ as $n$ varies from $2$ to $7$~\cite{guo2024passivity}.

Geometrically, $\{\bm{\mu}\}$ forms a compact region on the hyperbolic hypersurface defined by the determinant equality~\eqref{eq:determinant_equality} [Figs.~\ref{fig:Fig1}(b) and~\ref{fig:Fig2}(b)]. In logarithmic coordinates, $\{\ln \bm{\mu}\}$ forms a \textit{convex polytope} on a hyperplane (Fig.~\ref{fig:Fig3}).

Given the complexity of Horn's inequalities, it is useful to examine key subsets of inequalities valid for all $n$.

\noindent (1) Ostrowski's inequalities~\cite{ostrowski1959,horn2012}:
\begin{align}
\sigma^2_n g_k \leq \mu_k \leq \sigma^2_1 g_k, \quad \sigma^2_k g_n \leq \mu_k \leq \sigma^2_k g_1 \label{eq:ostrowski}.
\end{align}
(2) Weyl's inequalities~\cite{weyl1912}:
\begin{align}
    \mu_{i+j-1} \leq \sigma_i^2 g_j, \quad &\text{for } i+j-1 \leq n.\label{eq:Weyl-1}
\end{align}
(3) Lidskii-Wielandt inequalities~\cite{lidskii1950,wielandt1955extremum,li1999lidskii}:
\begin{align}
    \prod_{k=1}^r \mu_{i_k} \leq \prod_{k=1}^r \sigma_{i_k}^2 \prod_{j=1}^r g_j, \quad 
    \prod_{k=1}^r \mu_{i_k} \leq \prod_{j=1}^r \sigma_{j}^2 \prod_{k=1}^r g_{i_k},
\end{align}
for $1 \leq r \leq n-1$ and $1 \leq i_1 < \ldots < i_r \leq n$, which include Fan's inequalities~\cite{fan1949theorem} for $i_k = k$.

It is useful to identify specific attainable points within $\{\bm{\mu}\}$.  We choose $U$ to align the input coherence eigenmodes with the input scattering eigenchannels. Each squared singular value $\sigma_{i}^2$ then pairs with an input eigenvalue $g_{\pi_{i}^{l}}$ according to a permutation $\pi^l$.  Consequently,
\begin{equation}\label{eq:mu_star}
    \bm{\mu}[U] = \bm{\lambda}^{\downarrow}(S^{\dagger}S U G U^{\dagger}) = (\bm{\sigma}^{2} \circ \bm{g}_{\pi^{l}})^{\downarrow} \eqqcolon \bm{\mu}_{\star}^{l},
\end{equation}
where $\circ$ denotes the entrywise product and we used $\lamd{AB}=\lamd{BA}$ for square matrices $A$ and $B$~\cite[Theorem 2.8]{zhang2011a}. The $n!$ possible permutations yield $n!$ points $\{\bm{\mu}_\star\}$ within $\{\bm{\mu}\}$. Because $\{\ln \bm{\mu}\}$ is convex, it contains the \textit{convex hull} of all logarithms of these points:
\begin{equation}
    \operatorname{conv} \{ \ln \bm{\mu}_{\star} \} \subseteq \{\ln \bm{\mu}\}.
\end{equation}
This provides a simple yet useful inner bound for $\{\ln \bm{\mu}\}$.

\textit{Coherence spectra}---The set of attainable output coherence spectra $\{ \bm{\gamma} \}$ is obtained by $L_1$-normalization:
\begin{equation}\label{eq:attainable_gamma}
    \{\bm{\gamma}\} = \left\{\bm{\gamma} \in \Delta_n^{\downarrow} \mid \bm{\gamma}= \bm{x} / \lVert \bm{x} \rVert_{1}, \, \bm{x} \in \{\bm{\mu}\} \right\},
\end{equation}
where $\Delta_n^{\downarrow} = \{ \bm{x} \in \mathcal{D}_n \mid \lVert \bm{x} \rVert_{1} = 1 \}$ is the ordered probability simplex. Geometrically, $\{ \bm{\gamma} \}$ is the radial projection of $\{\bm{\mu}\}$ onto $\Delta_n^{\downarrow}$ [Figs.~\ref{fig:Fig1}(c) and~\ref{fig:Fig2}(c)].

\textit{Inverse problems}---We now address Question~2: Given $G$ and $S$, find a unitary matrix $U_{\mu}$ (or $U_{\gamma}$) that yields desired output eigenvalues $\bm{\mu}_{t}$ (or coherence spectrum $\bm{\gamma}_{t}$).

Constructing $U_{\mu}$ for a target $\bm{\mu}_{t}$ is equivalent to the inverse Horn problem, which has exact constructive solutions only for $n=2$ and $3$~\cite{caoRealZeroPolynomials2018}. For arbitrary $n$, we reformulate this as a manifold optimization problem~\cite{absil2008,boumal2023}:
\begin{equation}\label{eq:objective-lambda}
    \min_{U \in U(n)} f_{\mu}(U) = \lVert \bm{\mu}[U] - \bm{\mu}_t \rVert_2^2,
\end{equation}
where $\lVert \cdot \rVert_2$ denotes the $L_{2}$-norm. To solve~\eqref{eq:objective-lambda}, we first derive the Euclidean gradient of $f_{\mu}(U)$ in the space of $n \times n$ complex matrices (see~SM~II~\cite{SM} for the derivation and SM~V for the treatment of eigenvalue degeneracies):
\begin{equation}\label{eq:grad}
    \nabla f_{\mu}(U) = 2S^{\dagger}(V D_{\mu} V^{\dagger})SUG,
\end{equation}
where $V$ is the unitary matrix satisfying $\Gamma[U] = V \operatorname{diag}(\bm{\mu}[U])V^{\dagger}$, and $D_{\mu} = \operatorname{diag} \left[ 2(\bm{\mu}[U]-\bm{\mu}_t) \right]$. From the Euclidean gradient, we compute the Riemannian gradient in $U(n)$ via projection (see~SM~VI~\cite{SM}), and approximate the Riemannian Hessian using finite differences~\cite{boumal2015}.  We solve~\eqref{eq:objective-lambda} using a trust-region method~\cite{genrtr} via the Manopt toolbox~\cite{manopt} (see~SM~IV~\cite{SM}).

\begin{figure}[tbp]
\centering
\includegraphics[width=0.48\textwidth]{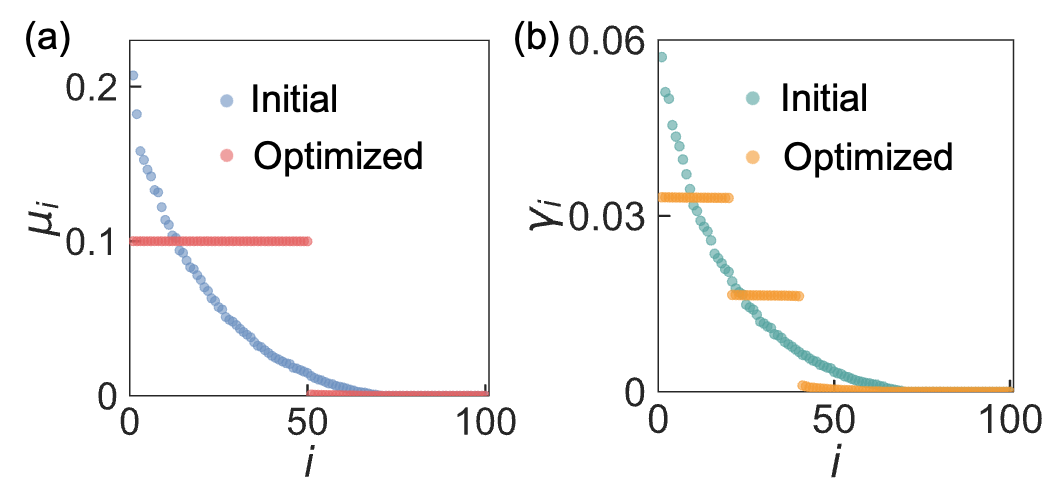}
\caption{Initial and optimized output (a) eigenvalues $\bm{\mu}$ and (b) coherence spectra $\bm{\gamma}$ for an $n=100$-port system.}
\label{fig:Fig4}
\end{figure}

We demonstrate this algorithm with two examples.  First, for the $n=3$ case in Fig.~\ref{fig:Fig2}(b), we compute $U_{\mu,a}$ and $U_{\mu,b}$ that achieve two distinct target output eigenvalues $\bm{\mu}_{t,a}$ and $\bm{\mu}_{t,b}$ (see part~\ref{sec:example_3_port} of End Matter). Second, we consider an $n=100$ system [Fig.~\ref{fig:Fig4}(a)] where the initial output eigenvalues $\bm{\mu}$ approximately follow a power-law distribution (blue).  We determine $U_{\mu}$ that reshapes the output eigenvalues $\bm{\mu}[U_{\mu}]$ into a two-step distribution (red).

We construct $U_{\gamma}$ for a target coherence spectrum $\bm{\gamma}_t$ by solving a similar manifold optimization problem:
\begin{equation}\label{eq:objective-gamma}
    \min_{U \in U(n)} f_{\gamma}(U) = \lVert \bm{\gamma}[U] - \bm{\gamma}_t \rVert_2^2.
\end{equation}
We derive the Euclidean gradient
(see~SM~III~\cite{SM}):
\begin{equation}\label{eq:grad_gamma}
    \nabla f_{\gamma}(U) = 2S^{\dagger}\left[ \frac{V D_{\gamma} V^{\dagger}}{\operatorname{Tr}\Gamma[U]} - \frac{\bm{h}_{\gamma}^T\bm{\mu}[U]}{(\operatorname{Tr} \Gamma[U] )^2} I_n \right] S U G,
\end{equation}
where $V$ is defined as before, $I_n$ is the $n\times n$ identity matrix, $\bm{h}_{\gamma} = 2 \left(\bm{\mu}[U]/\operatorname{Tr}\Gamma[U]-\bm{\gamma}_t \right)$, and $D_{\gamma} = \operatorname{diag}(\bm{h}_{\gamma})$.  The remaining optimization procedure is identical.  To illustrate, for the $n=100$ example, we compute $U_{\gamma}$ that reshapes the output coherence spectrum from an initial approximately power-law distribution (green) into a target three-step distribution (orange) [Fig.~\ref{fig:Fig4}(b)].

\textit{Applications}---We apply our theory to address two physical questions: Given a scattering matrix $S$, what input coherence spectra $\bm{g}$ can produce (1) a fully coherent output, and (2) a fully incoherent output?

We establish that a fully coherent output with $\bm{\gamma}=(1,0,\dots,0)$ is attainable if and only if
\begin{equation}\label{eq:coherent_criteria}
    \lVert \bm{g} \rVert_0 + \operatorname{rank} S \leq n+1, \quad \text{and} \quad \operatorname{rank}S \geq 1.
\end{equation}
To show sufficiency of \eqref{eq:coherent_criteria}, choose $U$ to align the input coherence eigenmodes with the input scattering eigenchannels so that the eigenvalues are paired as
\begin{equation}\label{eq:coherent_alignment}
\begin{array}{r@{\;=\;(\,}c@{\ }c@{\ }c@{\ }c@{\ }c@{\ }c@{\ }c@{\ }c@{\ }c@{\ }c}
\bm{g}_{\pi} & g_1,      & 0,        & \ldots, & 0, & 0, & \ldots, & 0\,,       & g_2, & \ldots, & g_k), \\
\bm{\sigma}  & \sigma_1, & \sigma_2, & \ldots, & \sigma_r, & 0,   & \ldots, & 0,   & 0, & \ldots, & 0\,),
\end{array}
\end{equation}
where $k = \lVert \bm{g} \rVert_0$ and $r = \operatorname{rank} S$. The output wave is then fully coherent, with $\bm{\mu}[U] = (\sigma_1^2 g_1, 0, \ldots, 0)$. Necessity of \eqref{eq:coherent_criteria} follows from the rank constraint~\eqref{eq:rank}, since a fully coherent output has rank one.

We establish that a fully incoherent output with $\bm{\gamma}=(1/n, \dots, 1/n)$ is attainable if and only if
\begin{equation}\label{eq:incoherentcriteria}
    \sigma_1^2 g_n = \sigma_2^2 g_{n-1} = \dots = \sigma_n^2 g_1 = \mu > 0.
\end{equation}
To show sufficiency of \eqref{eq:incoherentcriteria}, choose $U'$ to align the input coherence eigenmodes with the input scattering eigenchannels so that $\sigma_i$ pairs with $g_{n+1-i}$ for every $i$. The output wave is then fully incoherent, with $\bm{\mu}[U'] = (\mu, \ldots, \mu)$. To show necessity of \eqref{eq:incoherentcriteria}, note that a fully incoherent output has $\bm{\mu} = (\mu, \ldots, \mu)$ with $\mu > 0$. Weyl's inequality~\eqref{eq:Weyl-1} with $j = n + 1 - i$ gives $\mu \leq \sigma_i^2 g_{n+1-i}$ for $i = 1, \dots, n$, and the determinant equality~\eqref{eq:determinant_equality} gives $\mu^n = \prod_{i=1}^n \sigma_i^2 g_{n+1-i}$. Hence every $\sigma_i^2 g_{n+1-i}$ equals $\mu$.

\textit{Conclusion}---We have developed a complete theory of coherence spectrum transformation in nonunitary scattering. For any linear system and input coherence, the attainable output eigenvalue spectra are exactly determined by a determinant equality and Horn's inequalities. Any attainable spectrum is physically realizable through unitary control of the input; we solve this inverse problem via manifold optimization. We further establish necessary and sufficient conditions for fully coherent or fully incoherent output. This theory applies universally across wave platforms, providing a foundation for coherence engineering through scattering.

This work is supported by the Jack Kilby/Texas Instruments Endowed Faculty Fellowship. S.L. and C.G. acknowledge support from the Texas Quantum Institute (TQI) at The University of Texas at Austin.

\textit{Data availability}---There are no publicly available research data or software supporting this manuscript. Requests for further information or data should be sent to the authors.

\nocite{neumann1929,dieci2012,petersen2012,MESTI,lin2022_APF,lewis1996,lewis1999}
%

\clearpage

\section*{End Matter}
\appendix

\begingroup
\setlength{\abovedisplayskip}{6pt}
\setlength{\belowdisplayskip}{6pt}
\setlength{\abovedisplayshortskip}{3pt}
\setlength{\belowdisplayshortskip}{3pt}

\setlength{\abovecaptionskip}{4pt}
\setlength{\belowcaptionskip}{2pt}
\setlength{\textfloatsep}{12pt}
\setlength{\intextsep}{10pt}

\setcounter{secnumdepth}{2}
\setcounter{section}{0}

\renewcommand{\appendixname}{}
\renewcommand{\thesection}{\Alph{section}}
\renewcommand{\thesubsection}{\arabic{subsection}}
\setcounter{equation}{0}
\counterwithin*{equation}{section}
\renewcommand{\theequation}{\thesection\arabic{equation}}

\section{Proof of the main result [Eqs.~\eqref{eq:determinant_equality}--\eqref{eq:admissible_triple}]}
\label{sec:proof_Horn}

The proof rests on a lemma on the singular values of matrix products~\cite{fulton2000,bhatia2001}.

\begin{lemma*}
    A triple of non-negative real $n$-dimensional vectors $(\bm{a},\bm{b},\bm{c})$, each sorted in non-increasing order, occurs as the singular values of $n \times n$ complex matrices $A$, $B$, and their product $C=AB$, respectively, if and only if
    \begin{align}
        \prod_{k=1}^n c_k &= \prod_{i=1}^n a_i \prod_{j=1}^n b_j, \label{eq:horn_singular_det_em} \\
        \prod_{k \in K} c_k &\leq \prod_{i \in I} a_i \prod_{j \in J} b_j, \label{eq:horn_singular_ineq_em}
        \\
        \prod_{k \in \bar{K}} c_k &\geq \prod_{i \in \bar{I}} a_i \prod_{j \in \bar{J}} b_j, \label{eq:horn_singular_ineq_em_c}
    \end{align}
    for all $(I,J,K) \in T_r^n$ and $r=1,2,\dots,n-1$. Here $\bar{I}$, $\bar{J}$, $\bar{K}$ are the complements of $I$, $J$, $K$ in $\{1,\ldots,n\}$.
\end{lemma*}
\begin{proof}
The lemma was proved for strictly positive $(\bm{a},\bm{b},\bm{c})$ in Ref.~\cite[Theorem~16]{fulton2000} and extended to non-negative vectors in Ref.~\cite[Theorem~4.3]{bercovici2015}.
\end{proof}

We now translate the lemma to eigenvalues of positive semidefinite matrices.

\begin{theorem}\label{theorem:positive-definite}
    A triple of non-negative real $n$-dimensional vectors $(\bm{x},\bm{y},\bm{z})$, each sorted in non-increasing order, occurs as the eigenvalues of $n\times n$ positive semidefinite Hermitian matrices $M$, $N$, and their product $MN$, respectively, if and only if
    \begin{align}
        \prod_{k=1}^n z_k &= \prod_{i=1}^n x_i \prod_{j=1}^n y_j, \label{eq:horn_pd_det_em} \\
        \prod_{k \in K} z_k &\leq \prod_{i \in I} x_i \prod_{j \in J} y_j, \label{eq:horn_pd_ineq_em} \\
        \prod_{k \in \bar{K}} z_k &\geq \prod_{i \in \bar{I}} x_i \prod_{j \in \bar{J}} y_j, \label{eq:horn_pd_ineq_em_c}
    \end{align}
    for all $(I,J,K) \in T_r^n$ and $r=1,2,\dots,n-1$.
\end{theorem}

\begin{proof}
    Let $X^{1/2}$ denote the unique positive semidefinite square root of a positive semidefinite matrix $X$~\cite[Theorem 7.4]{zhang2011a}. The cyclic property of eigenvalues~\cite[Theorem 2.8]{zhang2011a} gives
    \begin{align}
        \lamd{MN}
        = \lamd{M^{1/2}M^{1/2}N}
        = \lamd{M^{1/2}NM^{1/2}}.
    \end{align}
    Since $M^{1/2}NM^{1/2} = (N^{1/2}M^{1/2})^\dagger (N^{1/2}M^{1/2})$ is positive semidefinite~\cite[Theorem 7.2.7(a)]{horn2012}, the eigenvalues of $MN$ are real and non-negative.

    \emph{Necessity.} Let $M$, $N$, and $MN$ have eigenvalues $\bm{x}$, $\bm{y}$, and $\bm{z}$, and set $A := M^{1/2}$, $B := N^{1/2}$, and $C := AB$. Being positive semidefinite, $A$ and $B$ have singular values $\bm{\sigma}(A)=\sqrt{\bm{x}}$ and $\bm{\sigma}(B)=\sqrt{\bm{y}}$, with square roots taken entrywise. The singular values of $C$ are the square roots of the eigenvalues of $C^\dagger C$:
    \begin{align}
        \lamd{C^\dagger C}
        &= \lamd{(AB)^\dagger(AB)}
        = \lamd{BA^2B}
         \nonumber\\
        &= \lamd{N^{1/2}MN^{1/2}} = \lamd{MN}
        = \bm{z},
    \end{align}
    so $\bm{\sigma}(C)=\sqrt{\bm{z}}$. By the Lemma, $(\sqrt{\bm{x}},\sqrt{\bm{y}},\sqrt{\bm{z}})$ satisfies~\eqref{eq:horn_singular_det_em}--\eqref{eq:horn_singular_ineq_em_c}; squaring gives~\eqref{eq:horn_pd_det_em}--\eqref{eq:horn_pd_ineq_em_c}.

    \emph{Sufficiency.} If $(\bm{x},\bm{y},\bm{z})$ satisfies~\eqref{eq:horn_pd_det_em}--\eqref{eq:horn_pd_ineq_em_c}, then $(\sqrt{\bm{x}},\sqrt{\bm{y}},\sqrt{\bm{z}})$ satisfies~\eqref{eq:horn_singular_det_em}--\eqref{eq:horn_singular_ineq_em_c}, and the Lemma provides $n\times n$ matrices $A$ and $B$ with $\bm{\sigma}(A)=\sqrt{\bm{x}}$, $\bm{\sigma}(B)=\sqrt{\bm{y}}$, and $\bm{\sigma}(AB)=\sqrt{\bm{z}}$. The matrices $M:=A^\dagger A$ and $N:=BB^\dagger$ are positive semidefinite, with eigenvalues $\lamd{M} = \bm{\sigma}^2(A)=\bm{x}$ and $\lamd{N} = \bm{\sigma}^2(B^\dagger)=\bm{\sigma}^2(B)=\bm{y}$, and the eigenvalues of $MN=A^\dagger ABB^\dagger$ are
    \begin{align}
        \lamd{MN}
        &= \lamd{A^\dagger ABB^\dagger} = \lamd{B^\dagger A^\dagger A B}\nonumber\\
        &= \lamd{(AB)^\dagger(AB)}
        = \bm{\sigma}^2(AB)
        = \bm{z}.
    \end{align}
\end{proof}

We now prove our main theorem:

\begin{theorem}
    For an $n$-port system with scattering matrix $S$ and input coherence spectrum $\bm{g}$, let $\{\bm{\mu}\} \coloneqq \bigl\{\bm{\mu}[U] \mid U \in U(n) \bigr\}$ denote the set of attainable output eigenvalues, and let $\Omega$ denote the set of vectors in $\mathcal{D}_n$ satisfying the determinant equality~\eqref{eq:determinant_equality} and the Horn inequalities~\eqref{eq:upper_inequality} and~\eqref{eq:lower_inequality} for all admissible triples~\eqref{eq:admissible_triple}. Then
    \begin{equation}
        \{\bm{\mu}\} = \Omega.
    \end{equation}
\end{theorem}

\begin{proof}
    For any $U \in U(n)$,
    \begin{equation}\label{eq:E-mu_U}
        \bm{\mu}[U] = \lamd{S U G U^\dagger S^\dagger} = \lamd{S^\dagger S U G U^\dagger},
    \end{equation}
    where we used $\lamd{AB}=\lamd{BA}$ for square matrices. Thus $\bm{\mu}[U]$ is the eigenvalue vector of a product of two positive semidefinite matrices with spectra $\bm{\sigma}^2$ and $\bm{g}$, and the necessity part of Theorem~\ref{theorem:positive-definite} gives $\bm{\mu}[U] \in \Omega$.

    Conversely, let $\bm{z} \in \Omega$. By the sufficiency part of Theorem~\ref{theorem:positive-definite}, there exist positive semidefinite matrices $M$ and $N$ with $\lamd{M} = \bm{\sigma}^2$, $\lamd{N} = \bm{g}$, and $\lamd{MN} = \bm{z}$. Hermitian matrices with equal spectra are unitarily similar, so $M = X S^\dagger S X^\dagger$ and $N = Y G Y^\dagger$ for some $X, Y \in U(n)$. With $U \coloneqq X^\dagger Y$,
    \begin{align}
        \bm{\mu}[U] &= \lamd{S^\dagger S U G U^\dagger} = \lamd{S^\dagger S X^{\dagger} Y G Y^{\dagger}X} \nonumber \\
        &= \lamd{X S^\dagger S X^\dagger Y G Y^\dagger} = \lamd{MN} = \bm{z}.
    \end{align}
    Hence $\{\bm{\mu}\} = \Omega$.
\end{proof}

\section{Complementary inequalities with and without zero entries}
\label{sec:zero_eigenvalue}

\begin{figure}[tb]
\centering
\includegraphics[width=0.85\columnwidth]{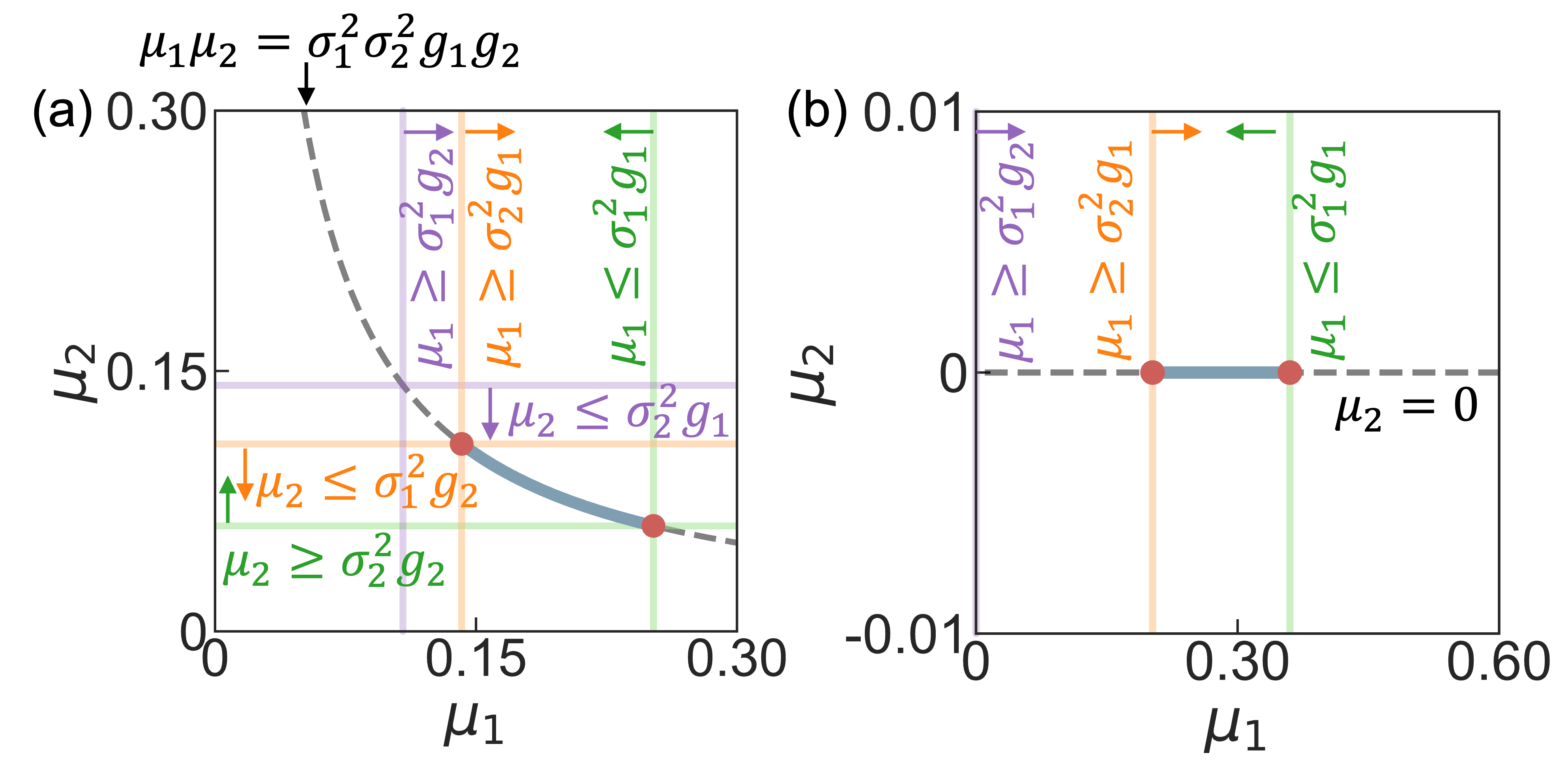}
\caption{Attainable output eigenvalues $\{\bm{\mu}\}$ for $n=2$ with $\bm{\sigma}=(0.60,0.45)$. Gray dashed curve: the determinant equality $\mu_1\mu_2=\sigma_1^2\sigma_2^2 g_1 g_2$. Each color (green, orange, purple) marks one upper bound and its complementary lower bound, whose boundary lines are orthogonal. (a) For $\bm{g}=(0.70,0.30)$ the two bounds of each pair are equivalent, and intersecting the curve with either half-plane of each color gives $\{\bm{\mu}\}$ (blue). (b) For $\bm{g}=(1.00,0.00)$ the determinant equality forces $\mu_2=0$; the bounds on $\mu_2$ are trivial and not shown, and the bounds on $\mu_1$ (vertical) delimit $\{\bm{\mu}\}$.}
\label{fig:FigE1}
\end{figure}

Two $n=2$ examples show how the complementary inequalities~\eqref{eq:lower_inequality} behave when all components of $\bm{g}$ and $\bm{\sigma}$ are strictly positive and when some are zero. Both use the polarizer of Fig.~\ref{fig:Fig1}, $\bm{\sigma}=(0.60,0.45)$.

For $\bm{g}=(0.70,0.30)$, the main theorem gives
\begin{align}
    &\{ \bm{\mu} \} = \Big\{(\mu_1, \mu_2)\in \mathcal{D}_2 \;\Big|
    \mu_1\mu_2=\sigma_1^2\sigma_2^2 g_1 g_2 = 0.02, \nonumber \\
    &\mu_1 \le \sigma_1^2 g_1 = 0.25,
    \mu_2 \le \sigma_1^2 g_2 = 0.11,
    \mu_2 \le \sigma_2^2 g_1 = 0.14,
    \nonumber \\
    &\mu_2 \ge \sigma_2^2 g_2 = 0.06,
    \mu_1 \ge \sigma_2^2 g_1 = 0.14,
    \mu_1 \ge \sigma_1^2 g_2 = 0.11 \Big\}. \label{eq:n=2-example-positive}
\end{align}
Because the determinant is strictly positive, each lower bound is the determinant equality divided by one upper bound, so the two rows of inequalities are equivalent. In Fig.~\ref{fig:FigE1}(a), the determinant equality is the gray dashed curve, and each equivalent pair bounds two orthogonal half-planes drawn in one color (green, orange, purple). The set $\{\bm{\mu}\}$ (blue) is the intersection of the curve with one half-plane of each color.

For the fully coherent input $\bm{g}=(1.00,0.00)$, it gives
\begin{align}
    &\{ \bm{\mu} \} = \Big\{(\mu_1, \mu_2)\in \mathcal{D}_2 \;\Big|
    \mu_1\mu_2=\sigma_1^2\sigma_2^2 g_1 g_2 = 0.00, \nonumber \\
    &\mu_1 \le \sigma_1^2 g_1 = 0.36,
    \mu_2 \le \sigma_1^2 g_2 = 0.00,
    \mu_2 \le \sigma_2^2 g_1 = 0.20,
    \nonumber \\
    &\mu_2 \ge \sigma_2^2 g_2 = 0.00,
    \mu_1 \ge \sigma_2^2 g_1 = 0.20,
    \mu_1 \ge \sigma_1^2 g_2 = 0.00 \Big\}. \label{eq:n=2-example-semidefinite}
\end{align}
Here the determinant equality forces $\mu_2=0$, the horizontal dashed line in Fig.~\ref{fig:FigE1}(b). Every bound on $\mu_2$ is then trivial and is not drawn. The set $\{\bm{\mu}\}$ is fixed by the bounds on $\mu_1$ alone: $\mu_1\le\sigma_1^2 g_1=0.36$ and $\mu_1\ge\sigma_2^2 g_1=0.20$. The lower bound is no longer implied by an upper bound, so the complementary inequalities must be kept.

\section{Inverse problem for the $n=3$ example}
\label{sec:example_3_port}

We solve the inverse problem for the $n=3$ example of Fig.~\ref{fig:Fig2}(b) (reproduced here as Fig.~\ref{fig:FigE2}). The scattering matrix is the waveguide transmission matrix $t$ given in Eq.~(S2) of SM~I~\cite{SM}, and the input coherency matrix is
\begin{equation}
    G = \fnpmatrix{0.53 & 0.02 + 0.10i & 0.03 + 0.10i \\
    0.02 - 0.10i & 0.34 & 0.02 - 0.04i \\ 0.03 - 0.10i & 0.02 + 0.04i & 0.13},
\end{equation}
yielding the initial output eigenvalues (brown circle)
\begin{equation}
    \bm{\mu} = (0.35, 0.12, 0.06).
\end{equation}
We seek a unitary matrix $U_{\mu}$ such that $\bm{\mu}[U_{\mu}]$ matches a target $\bm{\mu}_t$. We consider two targets. The first, $\bm{\mu}_{t,a}$ (red triangle), lies at a vertex of the attainable set $\{\bm{\mu}\}$:
\begin{equation}
    \bm{\mu}_{t,a} = (0.24, 0.24, 0.04).
\end{equation}
The second, $\bm{\mu}_{t,b}$ (purple square), lies in the interior of $\{\bm{\mu}\}$:
\begin{equation}
    \bm{\mu}_{t,b} = (0.34, 0.18, 0.04).
\end{equation}
Our optimization algorithm yields the unitary matrices
\begin{gather}
    U_{\mu,a} = \fnpmatrix{-0.72 + 0.11i & -0.19 + 0.16i & 0.56+0.31i \\
    -0.26 + 0.13i & 0.58 - 0.76i & 0.03+0.04i \\
    -0.56-0.25i & -0.16-0.02i & -0.36-0.68i}, \\
    U_{\mu,b} = \fnpmatrix{-0.40 - 0.57i & 0.16 - 0.59i & -0.34-0.16i \\
    -0.26 + 0.12i & 0.70 + 0.14i & -0.12+0.63i \\
    0.38-0.54i & -0.35-0.05i & 0.05+0.66i},
\end{gather}
which achieve $\bm{\mu}[U_{\mu,a}] = \bm{\mu}_{t,a}$ and $\bm{\mu}[U_{\mu,b}] = \bm{\mu}_{t,b}$.

\begin{figure}[!b]
\centering
\includegraphics[width=0.7\columnwidth]{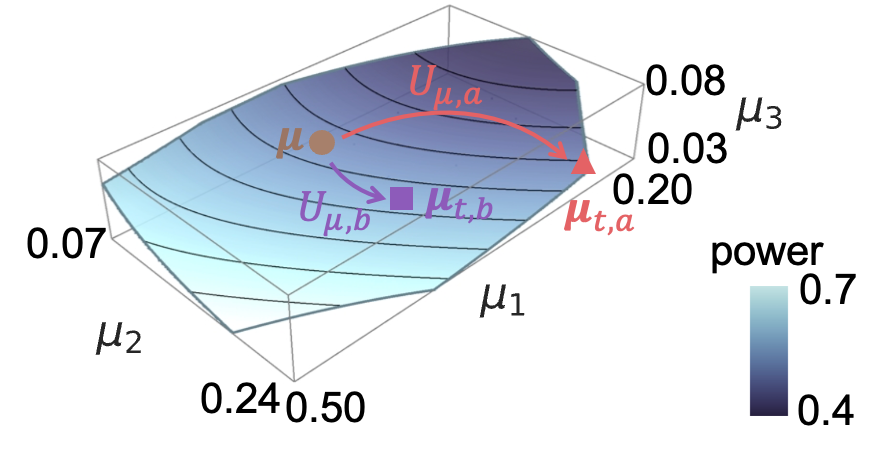}
\caption{Construction of $U_{\mu,a}$ and $U_{\mu,b}$ that transform the initial output eigenvalues $\bm{\mu}$ (brown circle) to the targets $\bm{\mu}_{t,a}$ (red triangle) and $\bm{\mu}_{t,b}$ (purple square) for the $n=3$ example.}
\label{fig:FigE2}
\end{figure}

\endgroup

\clearpage
\onecolumngrid
\setcounter{section}{0}
\setcounter{equation}{0}
\setcounter{figure}{0}
\counterwithout*{equation}{section}
\setcounter{secnumdepth}{1}
\makeatletter
\let\@hangfrom@section\savedhangfromsection
\let\@sectioncntformat\savedsectioncntformat
\makeatother
\renewcommand{\thesection}{SM~\Roman{section}}
\renewcommand{\theequation}{S\arabic{equation}}
\renewcommand{\thefigure}{S\arabic{figure}}
\renewcommand{\theHsection}{SM.\arabic{section}}
\renewcommand{\theHequation}{SM.\arabic{equation}}
\renewcommand{\theHfigure}{SM.\arabic{figure}}

\begin{center}
{\large\bfseries Supplemental Material for ``Coherence Spectrum Transformation\\ in Nonunitary Wave Scattering''}\\[2ex]
Shiyu Li and Cheng Guo\\[1ex]
{\small\itshape Department of Electrical and Computer Engineering and Microelectronics Research Center,\\ The University of Texas at Austin, Austin, Texas 78712, USA}
\end{center}
\vspace{2ex}

\section{Simulation details for the three-mode disordered waveguide example}\label{sec:waveguide_n=3}

In this section, we provide the simulation details for the three-mode disordered waveguide of Fig.~2 of the main text. The platform is a silicon slab waveguide (refractive index $3.48$) in air. The waveguide is $0.6\,\mu\text{m}$ wide and supports $n=3$ guided eigenmodes at the vacuum wavelength $\lambda_0 = 1.55\,\mu\text{m}$. We simulate transverse-magnetic propagation with the electric field polarized along $z$.
To induce strong mode mixing and scattering, the waveguide includes a $6\,\mu\text{m}$-long disordered region containing randomly distributed air holes. The hole radii are uniformly distributed between 20 and 50 nm, with a scatterer density of $20\,\mu\text{m}^{-2}$ and a minimum edge-to-edge separation of 40 nm.

The partially coherent input wave is described by a coherency matrix $G = \sum_{i=1}^{3} g_i |p_i\rangle\langle p_i|$ with eigenvalues
\begin{equation}\label{eq:waveguide_g}
    \bm{g} = (0.60, 0.30, 0.10).
\end{equation}
This matrix $G$ represents a statistical mixture of the guided eigenmodes $|p_i\rangle$ with weights $g_i$. The spatial field profiles of these eigenmodes are depicted by the blue shaded curves in Fig.~2(a) of the main text. The unitary mode converter generates arbitrary input states with the same power and coherence spectrum as $G$, defined as $G[U] = U G U^{\dagger}$ for $U \in U(3)$ [Eq.~(11) of the main text]. Physically, $G[U]$ represents a statistical mixture of transformed orthonormal modes $|p_i[U]\rangle$, whose spatial field profiles are shown as green shaded curves in Fig.~2(a).

We compute the wave propagation with the finite-difference frequency-domain (FDFD) method using the MESTI solver~\cite{SM-MESTI,SM-lin2022_APF} and extract the $3\times 3$ transmission matrix $t$ in the guided-mode basis, with entries rounded to two decimal places:
\begin{equation}\label{eq:waveguide_t}
    t = \begin{pmatrix}
        0.50 + 0.18i & 0.11 - 0.16i & 0.01 - 0.12i \\
        0.33 - 0.13i & -0.50 + 0.52i & 0.32 + 0.13i\\
        -0.01 + 0.20i & -0.23 - 0.14i & 0.37 - 0.59i
    \end{pmatrix}.
\end{equation}
Its singular values,
\begin{equation}\label{eq:waveguide_sigma}
    \bm{\sigma} = (0.90, 0.80, 0.50),
\end{equation}
are the effective amplitude transmissions of the three transmitting channels quoted in the main text.

Injecting $G[U]$ into the waveguide yields the transmitted coherency matrix $\Gamma[U] = t\, G[U]\, t^{\dagger}$. This output is a statistical mixture of modes $|q_i[U]\rangle$ (the eigenvectors of $\Gamma[U]$) with weights $\mu_i$ (the corresponding eigenvalues of $\Gamma[U]$). The spatial field profiles of these output modes for a representative $U$ are depicted by the orange shaded curves in Fig.~2(a) of the main text.

\section{Derivation of Eq.~(31) of the main text}\label{sec:grad_derivation}

In this section, we derive the Euclidean gradient given in Eq.~(31) of the main text for the objective function in Eq.~(30), reproduced here for convenience:
\begin{equation}\label{eq:objective-lambda-reproduce}
    f_{\mu}(U) = \lVert \bm{\mu}[U] - \bm{\mu}_t \rVert_2^2.
\end{equation}

\noindent \textit{Setup.}
To define the Euclidean gradient of $f_{\mu}: U(n) \to \mathbb{R}$, we extend its domain to the space of $n \times n$ complex matrices, $M_n(\mathbb{C})$, equipped with the real inner product
\begin{equation}\label{eq:inner_product}
    \langle A, B \rangle = \operatorname{Re}\left[\operatorname{Tr}(A^{\dagger}B)\right].
\end{equation}
The Euclidean gradient $\nabla f_{\mu}(U)$ is defined by
\begin{equation}\label{eq:egrad_definition}
    \mathrm{d}f_{\mu} = \langle \nabla f_{\mu}, \mathrm{d}U \rangle = \operatorname{Re}\left\{\operatorname{Tr}\left[(\nabla f_{\mu})^{\dagger} \mathrm{d}U\right]\right\}.
\end{equation}

\noindent \textit{Derivation.}
The differential of the objective function is
\begin{equation}\label{eq:df_mu_diff}
    \mathrm{d}f_{\mu} = 2\sum_{i=1}^n (\mu_i[U] - \mu_{t,i})\,\mathrm{d}\mu_i[U].
\end{equation}
We use the eigenvalue perturbation formula~\cite{SM-petersen2012}
\begin{equation}\label{eq:eigenvalue_perturb}
    \mathrm{d}\mu_i[U] = \operatorname{Tr}(v_i v_i^{\dagger} \mathrm{d}\Gamma[U]),
\end{equation}
where the $v_i = v_i[U]$ are orthonormal eigenvectors of $\Gamma[U]$, with $v_i$ corresponding to the eigenvalue $\mu_i[U]$. Equation~\eqref{eq:eigenvalue_perturb} assumes that the eigenvalues of $\Gamma[U]$ are distinct, as they are for a generic Hermitian matrix: two eigenvalues coincide only when three independent real parameters are tuned simultaneously~\cite{SM-neumann1929,SM-dieci2012}. The degeneracies that do arise in the optimization are discussed in~\ref{sec:degeneracies}.

Substituting Eq.~\eqref{eq:eigenvalue_perturb} into Eq.~\eqref{eq:df_mu_diff}, we obtain
\begin{equation}\label{eq:df_mu}
    \mathrm{d} f_{\mu} = \operatorname{Tr}\!\left(V D_{\mu} V^{\dagger}\, \mathrm{d}\Gamma[U]\right),
\end{equation}
where $V = (v_1,\ldots,v_n)$ is the eigenvector matrix of $\Gamma[U]$ and $D_{\mu} = 2\operatorname{diag}(\bm{\mu}[U] - \bm{\mu}_t)$.

Next, we express $\mathrm{d}\Gamma[U]$ in terms of $\mathrm{d}U$.  Differentiating $\Gamma[U] = S U G U^{\dagger} S^{\dagger}$ gives
\begin{equation}\label{eq:dGamma}
    \mathrm{d}\Gamma[U] = S(\mathrm{d}U)G U^{\dagger} S^{\dagger} + S U G(\mathrm{d}U^{\dagger})S^{\dagger}.
\end{equation}
Substituting Eq.~\eqref{eq:dGamma} into Eq.~\eqref{eq:df_mu} and applying the cyclic property of the trace, we obtain
\begin{equation}\label{eq:df_2}
\mathrm{d}f_{\mu} = \operatorname{Tr} \left(G U^{\dagger} S^{\dagger} V D_{\mu} V^{\dagger} S\,\mathrm{d}U + S^{\dagger} V D_{\mu} V^{\dagger} S U G\,\mathrm{d}U^{\dagger}\right).
\end{equation}
Because $G$ is Hermitian and $D_\mu$ is real diagonal, the identity $\operatorname{Tr}(A\,\mathrm{d}U + A^{\dagger}\mathrm{d}U^{\dagger}) = \operatorname{Re}\left[\operatorname{Tr}(2A\,\mathrm{d}U)\right]$ simplifies Eq.~\eqref{eq:df_2} to
\begin{equation}\label{eq:df_3}
    \mathrm{d}f_{\mu} = \operatorname{Re}\left\{\operatorname{Tr}\left[\left(2G U^{\dagger} S^{\dagger} V D_{\mu} V^{\dagger} S\right)\mathrm{d}U\right]\right\}.
\end{equation}
Comparing Eq.~\eqref{eq:df_3} with Eq.~\eqref{eq:egrad_definition}, we identify
\begin{equation}\label{eq:nabla_f_lambda}
    \nabla f_{\mu}(U) = 2 S^{\dagger}(V D_{\mu} V^{\dagger}) S U G,
\end{equation}
completing the derivation of Eq.~(31) of the main text.

\section{Derivation of Eq.~(33) of the main text}\label{sec:inverse_spectrum}

In this section, we derive the Euclidean gradient given in Eq.~(33) of the main text for the objective function in Eq.~(32) of the main text, reproduced here for convenience:
\begin{equation}\label{eq:objective-gamma-reproduce}
    f_{\gamma}(U) = \lVert \bm{\gamma}[U] - \bm{\gamma}_t \rVert_2^2.
\end{equation}
Using the same setup as in~\ref{sec:grad_derivation}, the Euclidean gradient $\nabla f_{\gamma}(U)$ is defined via the differential
\begin{equation}\label{eq:egrad_definition_gamma}
    \mathrm{d}f_{\gamma} = \langle \nabla f_{\gamma}, \mathrm{d}U \rangle = \operatorname{Re}\left\{\operatorname{Tr}\left[(\nabla f_{\gamma})^{\dagger} \mathrm{d}U\right]\right\}.
\end{equation}

\noindent \textit{Derivation.}
The differential of the objective function is
\begin{equation}\label{eq:df_gamma_1}
    \mathrm{d}f_{\gamma} = 2\sum_{i=1}^n 
    \Bigl(\frac{\mu_i[U]}{\operatorname{Tr}\Gamma[U]} - \gamma_{t,i}\Bigr)    \mathrm{d}\!\left(\frac{\mu_i[U]}{\operatorname{Tr}\Gamma[U]}\right).
\end{equation}
Applying the quotient rule, the identity $\mathrm{d}(\operatorname{Tr}\Gamma[U]) = \operatorname{Tr}(\mathrm{d}\Gamma[U])$, and Eq.~\eqref{eq:eigenvalue_perturb}, we obtain
\begin{align}\label{eq:dmuTrGamma}
    \mathrm{d}\!\left(\frac{\mu_i[U]}{\operatorname{Tr}\Gamma[U]}\right)
    = \operatorname{Tr}\!\left[\frac{(\operatorname{Tr}\Gamma[U])\,v_iv_i^{\dagger} - \mu_i[U] I_n}{(\operatorname{Tr}\Gamma[U])^2}
    \,\mathrm{d}\Gamma[U]\right].
\end{align}
Substituting Eq.~\eqref{eq:dmuTrGamma} into Eq.~\eqref{eq:df_gamma_1} gives
\begin{align}\label{eq:df_gamma_2}
    \mathrm{d}f_{\gamma}
    = \operatorname{Tr}\!\left[\left(
      \frac{VD_{\gamma}V^{\dagger}}{\operatorname{Tr}\Gamma[U]}
      - \frac{\bm{h}_{\gamma}^{T}\bm{\mu}[U]}{(\operatorname{Tr}\Gamma[U])^2}\,I_n
    \right)\mathrm{d}\Gamma[U]\right],
\end{align}
where $V = (v_1,\ldots,v_n)$ is the eigenvector matrix of $\Gamma[U]$, $\bm{h}_{\gamma} = 2\bigl(\bm{\mu}[U]/\operatorname{Tr}\Gamma[U] - \bm{\gamma}_t\bigr)$, and $D_{\gamma} = \operatorname{diag}(\bm{h}_{\gamma})$.

Substituting Eq.~\eqref{eq:dGamma} into Eq.~\eqref{eq:df_gamma_2}, expressing $\mathrm{d}f_{\gamma}$ in the form $\operatorname{Re}(\operatorname{Tr}[\,\cdot\, \mathrm{d}U])$, and comparing with Eq.~\eqref{eq:egrad_definition_gamma}, we identify
\begin{equation}\label{eq:nabla_f_gamma}
    \nabla f_{\gamma}(U) = 2S^{\dagger}\left[ \frac{V D_{\gamma} V^{\dagger}}{\operatorname{Tr}\Gamma [U]} - \frac{\bm{h}_{\gamma}^T\bm{\mu}[U]}{(\operatorname{Tr} \Gamma[U] )^2} I_n \right] S U G,
\end{equation}
completing the derivation of Eq.~(33) of the main text.

Equation~\eqref{eq:nabla_f_gamma} also relies on Eq.~\eqref{eq:eigenvalue_perturb} and therefore assumes distinct eigenvalues of $\Gamma[U]$. The normalization by $\operatorname{Tr}\Gamma[U]$ is smooth and positive, so the discussion of the degenerate case in~\ref{sec:degeneracies} applies to $f_{\gamma}$ without change.

\section{Details of the Riemannian manifold optimization}\label{sec:algorithm}

We solve the inverse problems of Eqs.~(30) and~(32) of the main text with the Riemannian trust-region method~\cite{SM-genrtr,SM-boumal2023}, implemented in Manopt~\cite{SM-manopt}. The method starts from a random unitary matrix, and each iteration performs four operations at the current iterate $U$:
\begin{enumerate}[label=(\arabic*), topsep=2pt, itemsep=1pt, parsep=0pt]
    \item Diagonalize $\Gamma[U]$ and sort its eigenvalues in non-increasing order.
    \item Evaluate the objective and its gradient, Eq.~\eqref{eq:nabla_f_lambda} [or Eq.~\eqref{eq:nabla_f_gamma}], projected onto the tangent space of $U(n)$ (\ref{sec:validation_riemannian}).
    \item Propose a trial point by approximately minimizing a quadratic model of the objective within a trust region around $U$, with the Hessian approximated by finite differences of the gradient~\cite{SM-boumal2015}.
    \item Accept the trial point as the next iterate if the objective decreases by at least a set fraction of the decrease predicted by the model; otherwise, shrink the trust region and return to~(3).
\end{enumerate}
The method terminates when the gradient norm falls below a prescribed threshold ($10^{-5}$ in our example) or the iteration limit ($1000$ in our example) is reached.

Three properties of this algorithm matter for degenerate eigenvalues (\ref{sec:degeneracies}). First, each spectrum is computed and sorted afresh, so no eigenvalue is tracked between iterates. Second, the gradient is evaluated only at finitely many points, the iterates and nearby points used for the finite-difference Hessian, never along a continuous path. Third, an accepted step always decreases the objective, so an inaccurate model costs at most a rejected trial point.

\section{Eigenvalue degeneracies in the manifold optimization}\label{sec:degeneracies}

The gradients of Eqs.~\eqref{eq:nabla_f_lambda} and~\eqref{eq:nabla_f_gamma}, used in~\ref{sec:algorithm}, rest on Eq.~\eqref{eq:eigenvalue_perturb}, which assumes that the eigenvalues of $\Gamma[U]$ are distinct. In our problems, however, eigenvalues can coincide. When $G$ or $S$ is rank-deficient, some eigenvalues of $\Gamma[U]$ vanish for every $U$. Step-like targets, such as that of Fig.~4(a) of the main text, drive many eigenvalues toward a common value. We show that such degeneracies leave the objective differentiable, with its gradient still given by Eq.~\eqref{eq:nabla_f_lambda} [or Eq.~\eqref{eq:nabla_f_gamma}], unless they involve nonzero eigenvalues with unequal targets. Degeneracies of that kind are generically avoided and cannot make the optimization unstable.

\noindent\textit{Types of degenerate eigenvalues.}
At a point $U$, let $\mu_1 \geq \dots \geq \mu_n$ be the eigenvalues of $\Gamma[U]$, paired in the objective with the targets $\mu_{t,1} \geq \dots \geq \mu_{t,n}$. A degenerate eigenvalue, of multiplicity $m \geq 2$, occupies a block $\mathcal{C} = \{k, \ldots, k+m-1\}$ of consecutive indices, with $\mu_k = \dots = \mu_{k+m-1}$. We distinguish three types:
\begin{enumerate}[label=(\arabic*), topsep=2pt, itemsep=1pt, parsep=0pt]
    \item degenerate zeros, with $\mu_j = 0$ for $j \in \mathcal{C}$;
    \item nonzero degeneracies with equal targets, with $\mu_{t,j}$ the same for all $j \in \mathcal{C}$;
    \item nonzero degeneracies with unequal targets, with the $\mu_{t,j}$, $j \in \mathcal{C}$, not all equal.
\end{enumerate}
Because the targets are sorted, a degeneracy of type~(3) straddles a step of the target.

\noindent\textit{Which degeneracies affect the gradient?}
Only those of type~(3). At a degenerate eigenvalue, the eigenvectors $v_j$, $j \in \mathcal{C}$, can be any orthonormal basis of the eigenspace, and the individual eigenvalues $\mu_j$ are not differentiable, so Eq.~\eqref{eq:eigenvalue_perturb} does not apply. Their sum, however, is differentiable~\cite{SM-lewis1996}:
\begin{equation}\label{eq:block_sum}
    \mathrm{d}\Bigl(\sum_{j\in\mathcal{C}}\mu_j[U]\Bigr) = \operatorname{Tr}\bigl(P_{\mathcal{C}}\,\mathrm{d}\Gamma[U]\bigr), \qquad P_{\mathcal{C}} = \sum_{j\in\mathcal{C}} v_j v_j^{\dagger},
\end{equation}
where the projector $P_{\mathcal{C}}$ onto the eigenspace does not depend on the chosen basis. For $m=1$, Eq.~\eqref{eq:block_sum} is Eq.~\eqref{eq:eigenvalue_perturb}.

\begin{proposition*}
If $\Gamma[U]$ has no degeneracy of type~(3), then $f_{\mu}$ is differentiable at $U$, and Eq.~\eqref{eq:nabla_f_lambda}, evaluated with any orthonormal eigenbasis of $\Gamma[U]$, gives its gradient.
\end{proposition*}
\begin{proof}
We write $\Gamma$ for $\Gamma[U]$. Equation~\eqref{eq:nabla_f_lambda} follows from Eq.~\eqref{eq:df_mu} by steps that do not use Eq.~\eqref{eq:eigenvalue_perturb}. It therefore suffices to show that Eq.~\eqref{eq:df_mu} holds, that is,
\begin{equation}\label{eq:df_mu_blocks}
    \mathrm{d}f_{\mu} = \sum_{j=1}^{n} 2(\mu_j - \mu_{t,j})\,v_j^{\dagger}\,\mathrm{d}\Gamma\,v_j
\end{equation}
for any orthonormal eigenbasis $\{v_j\}$, even though Eq.~\eqref{eq:eigenvalue_perturb} fails for the individual eigenvalues of a degenerate block. Expanding the square in Eq.~\eqref{eq:objective-lambda-reproduce} gives
\begin{equation}\label{eq:f_mu_split}
    f_{\mu} = \operatorname{Tr}(\Gamma^2) - 2\sum_{j=1}^{n}\mu_{t,j}\,\mu_j + \lVert\bm{\mu}_t\rVert_2^2.
\end{equation}
The first term is smooth, with differential 
\begin{equation}
\mathrm{d}\operatorname{Tr}(\Gamma^2) = 2\operatorname{Tr}(\Gamma\,\mathrm{d}\Gamma) = \sum_{j} 2\mu_j\,v_j^{\dagger}\,\mathrm{d}\Gamma\,v_j.    
\end{equation}
The last term is a constant. 
It remains to show that, to first order, 
\begin{equation}\label{eq:claim_sum}
 \mathrm{d} \sum_{j}\mu_{t,j}\mu_j = \sum_{j}\mu_{t,j}\,v_j^{\dagger}\,\mathrm{d}\Gamma\,v_j.   
\end{equation}
We group its terms by blocks of equal eigenvalues and check each block.

\textit{Blocks with a common target.} These include every nondegenerate eigenvalue and every degeneracy of type~(2). The terms of such a block add up to $\mu_{t,\mathcal{C}}\sum_{j\in\mathcal{C}}\mu_j$, where $\mu_{t,\mathcal{C}}$ is the common target. By Eq.~\eqref{eq:block_sum}, they change by 
\begin{equation}
 \mu_{t,\mathcal{C}} \,\mathrm{d} \sum_{j\in\mathcal{C}}\mu_j =  \mu_{t,\mathcal{C}}\operatorname{Tr}(P_{\mathcal{C}}\,\mathrm{d}\Gamma) = \sum_{j\in\mathcal{C}}\mu_{t,j}\,v_j^{\dagger}\,\mathrm{d}\Gamma\,v_j ,  
\end{equation}
whichever basis of the eigenspace is used.

\textit{The block of zero eigenvalues} [type~(1)]. Its targets may differ, so we show that both sides of Eq.~\eqref{eq:claim_sum} vanish for this block. The tool is a property of the null space. Write $\Gamma = AA^{\dagger}$ with $A = SUG^{1/2}$. A null vector $v$ satisfies $\lVert A^{\dagger}v\rVert^2 = v^{\dagger}\Gamma v = 0$, so $v^{\dagger}SUG^{1/2} = 0$ and, multiplying by $G^{1/2}$, $v^{\dagger}SUG = 0$. Both terms of Eq.~\eqref{eq:dGamma} then vanish between $v^{\dagger}$ and $v$:
\begin{equation}\label{eq:null_dGamma}
    v^{\dagger}\,\mathrm{d}\Gamma\,v = (v^{\dagger}S\,\mathrm{d}U)(GU^{\dagger}S^{\dagger}v) + (v^{\dagger}SUG)(\mathrm{d}U^{\dagger}S^{\dagger}v) = 0.
\end{equation}
Applied to each basis vector $v_j$ of the null space, Eq.~\eqref{eq:null_dGamma} makes every term on the right-hand side of Eq.~\eqref{eq:claim_sum} vanish. Summed over them, it gives
\begin{equation}\label{eq:null_trace}
    \sum_{j\in\mathcal{C}} v_j^{\dagger}\,\mathrm{d}\Gamma\,v_j = \operatorname{Tr}(P_{\mathcal{C}}\,\mathrm{d}\Gamma) = 0,
\end{equation}
so by Eq.~\eqref{eq:block_sum} the sum of the zero eigenvalues does not change to first order. Since $\Gamma$ is positive semidefinite, each of these eigenvalues lies between zero and this sum,
\begin{equation}\label{eq:zero_squeeze}
    0 \le \mu_j[U + \mathrm{d}U] \le \sum_{i\in\mathcal{C}} \mu_i[U + \mathrm{d}U], \qquad j \in \mathcal{C},
\end{equation}
so none of them changes to first order either: $\mathrm{d}\mu_j = 0$. Both sides of Eq.~\eqref{eq:claim_sum} therefore vanish for this block:
\begin{equation}
    \mathrm{d}\sum_{j\in\mathcal{C}}\mu_{t,j}\mu_j = \sum_{j\in\mathcal{C}}\mu_{t,j}\mathrm{d}\mu_j = 0 = \sum_{j\in\mathcal{C}}\mu_{t,j}\,v_j^{\dagger}\,\mathrm{d}\Gamma\,v_j.
\end{equation}

Summing over the blocks proves Eq.~\eqref{eq:claim_sum}, and hence Eq.~\eqref{eq:df_mu_blocks}.
\end{proof}

At a degeneracy of type~(3), the terms of the block weight the individual eigenvalues, which are not differentiable, with unequal targets. The objective can then have a kink, a point where its slope changes abruptly, and the right-hand side of Eq.~\eqref{eq:nabla_f_lambda} depends on the chosen basis. The same conclusions hold for $f_{\gamma}$ and Eq.~\eqref{eq:nabla_f_gamma}: $f_{\gamma}$ is $f_{\mu}$ with $\Gamma[U]$ replaced by $\Gamma[U]/\operatorname{Tr}\Gamma[U]$, which is smooth in $U$ and has the same eigenvectors, and with $\bm{\mu}_t$ replaced by $\bm{\gamma}_t$.

\noindent\textit{Does the optimization encounter type-(3) degeneracies?}
Generically, it does not. First, two eigenvalues of a Hermitian matrix coincide only when three independent real conditions hold~\cite{SM-neumann1929,SM-dieci2012}. Along a generic path in $U(n)$, two nonzero eigenvalues therefore approach each other and separate again without meeting, in an avoided crossing. Second, the algorithm does not even follow a path: it evaluates the gradient only at finitely many points (\ref{sec:algorithm}), which generically miss a set defined by three conditions. Third, the objective drives each eigenvalue toward its own target, so it tends to separate eigenvalues whose targets differ, as the numerical test below shows.

\noindent\textit{Can type-(3) degeneracies make the optimization unstable?}
No. The objective has no jumps: by Weyl's perturbation inequality~\cite{SM-weyl1912}, for the sorted eigenvalues of any Hermitian matrices $A$ and $B$,
\begin{equation}\label{eq:weyl}
    |\lambda_k(A)-\lambda_k(B)| \leq \lVert A-B\rVert
\end{equation}
so $\bm{\mu}[U]$, and with it the objective, varies continuously with $U$. The gradient stays bounded, because Eq.~\eqref{eq:nabla_f_lambda} contains no inverse gaps $1/(\mu_k-\mu_l)$; these appear only in the derivatives of eigenvectors, which the algorithm never computes. Where the gradient changes abruptly across a type-(3) degeneracy, the quadratic model may be inaccurate, but the acceptance test then rejects the trial point (\ref{sec:algorithm}), so the objective never increases. Because every spectrum is sorted afresh (\ref{sec:algorithm}), an exchange of two eigenvalues in the sorted order cannot cause either to be misidentified. Should an evaluation point land exactly on a type-(3) degeneracy, Eq.~\eqref{eq:nabla_f_lambda} evaluated with any eigenbasis would still give a Clarke subgradient of the objective~\cite{SM-lewis1999}, a generalization of the gradient to functions with kinks, and a small random perturbation of $U$ would lift the degeneracy.

\begin{figure}[h!]
\centering
\includegraphics[width=0.55\textwidth]{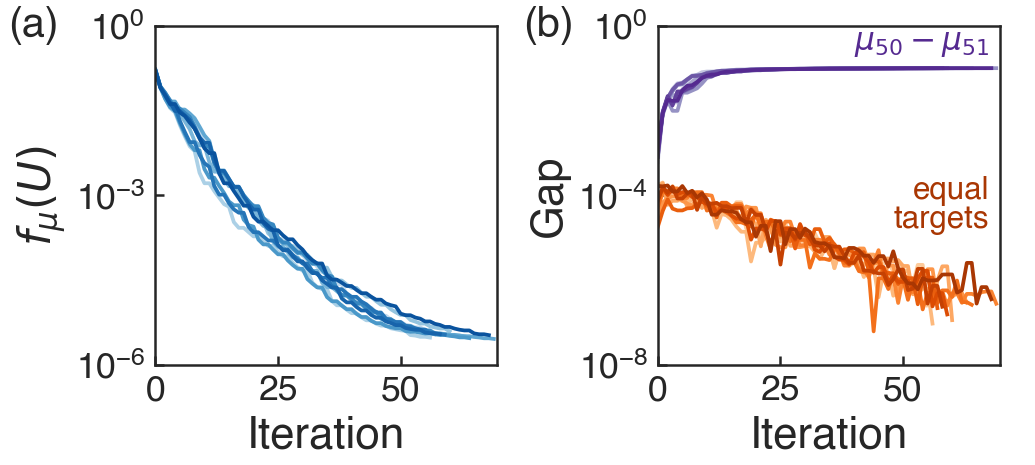}
\caption{Numerical test on the $n=100$ inverse problem of Fig.~4(a) of the main text, for the target $\bm{\mu}_t$ of Eq.~\eqref{eq:mu_t-SM}. Each curve is one of ten runs from random initializations. (a) Objective $f_{\mu}$. (b) Smallest gap between adjacent nonzero eigenvalues with equal targets (orange), and the gap $\mu_{50}-\mu_{51}$ between the only adjacent pair with unequal targets (purple).}
\label{fig:FigS1}
\end{figure}

\noindent\textit{Numerical test.} We test this analysis on the $n=100$ inverse problem of Fig.~4(a) of the main text: given $G$ and $S$, find the unitary $U_{\mu}$ that minimizes $f_{\mu}$ for the two-step target
\begin{equation}\label{eq:mu_t-SM}
    \bm{\mu}_t = (\underbrace{0.1,\ldots,0.1}_{50},\,\underbrace{0,\ldots,0}_{50}).
\end{equation}
In this example,
\begin{equation}\label{eq:ranks_example}
    \operatorname{rank} G = \lVert\bm{g}\rVert_0 = 70, \quad \operatorname{rank} S = 99.
\end{equation}
By the rank constraint [Eq.~(15) of the main text],
\begin{equation}\label{eq:rank_bound_example}
    69 \le \operatorname{rank}\Gamma[U] \le 70,
\end{equation}
so $\bm{\mu}[U]$ has at most $31$ zeros, whereas $\bm{\mu}_t$ has $50$. The target therefore cannot be attained, only approximated.

We solve this problem with the trust-region method of~\ref{sec:algorithm}, from ten random initializations. The optimization is stable and efficient [Fig.~\ref{fig:FigS1}(a)]. In every run, $f_{\mu}$ never increases, falls by more than four orders of magnitude, and ends between $2.9\times10^{-6}$ and $4.1\times10^{-6}$ after $55$ to $69$ iterations. The final value is nonzero because the target cannot be attained. That all runs end at nearly the same value is consistent with the absence of spurious local minima.

We also monitor the three types of degeneracy. Degeneracies of type~(1) are present throughout: $\operatorname{rank}\Gamma[U] = 70$ at every iterate, so zero is an eigenvalue of multiplicity $30$. Degeneracies of type~(2) never become exact: as the target draws $50$ eigenvalues toward $0.1$ and the rest toward $0$, the gaps between adjacent nonzero eigenvalues shrink, but the smallest stays above $6\times10^{-8}$, many orders of magnitude above machine precision [Fig.~\ref{fig:FigS1}(b)]. Degeneracies of type~(3) do not occur either: for the target~\eqref{eq:mu_t-SM}, such a degeneracy requires $\mu_{50} = \mu_{51}$, yet the gap $\mu_{50} - \mu_{51}$ grows from about $10^{-3}$ to $0.099$ as the objective drives the two eigenvalues apart [Fig.~\ref{fig:FigS1}(b)]. The only degeneracies that occur are thus of type~(1), which the Proposition shows to be harmless, as the steady descent in Fig.~\ref{fig:FigS1}(a) confirms.

\section{Derivation of the Riemannian gradients}\label{sec:validation_riemannian}

\begin{figure}[hbt]
\centering
\includegraphics[width=0.35\textwidth]{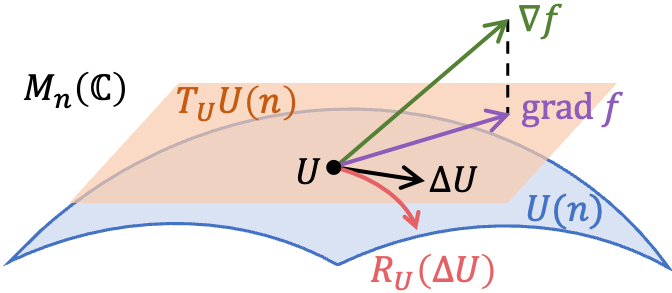}
\caption{Optimization on the unitary group $U(n) \subseteq M_n(\mathbb{C})$.  The Euclidean gradient $\nabla f$ (green) resides in the ambient space $M_n(\mathbb{C})$.  The Riemannian gradient $\operatorname{grad} f$ (purple) is the orthogonal projection of $\nabla f$ onto the tangent space $T_U U(n)$ at $U$.  The retraction $R_U(\Delta U)$ (red) maps a tangent vector $\Delta U \in T_U U(n)$ back onto $U(n)$.}
\label{fig:FigS2}
\end{figure}

In this section, we derive the Riemannian gradients for the objective functions $f_{\mu}(U)$ and $f_{\gamma}(U)$ in Eqs.~(30) and (32) of the main text and verify them numerically.

\noindent \textit{Riemannian structure of $U(n)$.} The unitary group $U(n)$ is a Riemannian manifold embedded in $M_n(\mathbb{C})$, inheriting its Riemannian metric from the ambient real inner product defined in Eq.~\eqref{eq:inner_product}.  The tangent space at $U \in U(n)$ consists of all matrices of the form $U\Omega$, where $\Omega$ is skew-Hermitian:
\begin{equation}
    T_U U(n) = \{U\Omega \mid \Omega^\dagger = -\Omega\}.
\end{equation}

\noindent \textit{Riemannian gradient.}
As illustrated in Fig.~\ref{fig:FigS2}, the Riemannian gradient $\operatorname{grad} f(U)$ is the orthogonal projection of the Euclidean gradient $\nabla f(U)$ onto $T_U U(n)$:
\begin{equation}\label{eq:grad_f_formula}
    \operatorname{grad} f(U) = \operatorname{Proj}_U \big[\nabla f(U)\big],
\end{equation}
where, for any matrix $Z \in M_n(\mathbb{C})$,
\begin{equation}
    \operatorname{Proj}_U(Z) = \frac{1}{2}U\!\left(U^\dagger Z - Z^\dagger U\right).
\end{equation}

\begin{figure}[thb]
\centering
\includegraphics[width=0.48\textwidth]{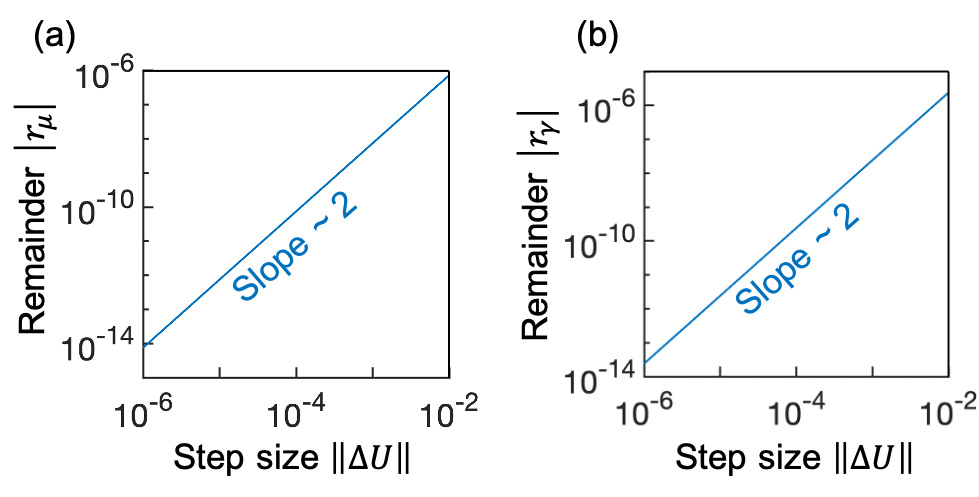}
\caption{Taylor approximation test for the Riemannian gradients of (a) $f_{\mu}$ and (b) $f_{\gamma}$.  The log--log plots of the first-order remainder $|r(\Delta U)|$ versus step size $\|\Delta U\|$ exhibit a slope of 2, verifying the analytical Riemannian gradients.}
\label{fig:FigS3}
\end{figure}

\noindent \textit{Validation.}
We validate the Riemannian gradients using a numerical test based on Taylor approximation~\cite{SM-boumal2023}.  Let $\Delta U \in T_U U(n)$ be a tangent vector at $U$.  The retraction
\begin{equation}
    R_U(\Delta U) = U\exp(U^\dagger \Delta U)
\end{equation}
maps $\Delta U$ onto $U(n)$.  A Taylor expansion gives
\begin{equation}
    f\big(R_U(\Delta U)\big) - f(U) = \langle \operatorname{grad} f(U), \Delta U \rangle + r(\Delta U),
\end{equation}
where the remainder $r(\Delta U) = \mathcal{O}\!\left(\|\Delta U\|^2\right)$, with $\|\Delta U\| = \sqrt{\langle \Delta U, \Delta U \rangle}$. If the derived $\operatorname{grad} f(U)$ is correct, the remainder $r(\Delta U)$ should decay quadratically as $\|\Delta U\| \to 0$, corresponding to a slope of 2 on a log--log plot.  Figure~\ref{fig:FigS3} confirms this quadratic scaling for both $f_{\mu}$ and $f_{\gamma}$, thereby validating our analytical derivations.

\makeatletter\global\let\@FMN@list\@empty\makeatother
%

\end{document}